\documentclass{aa}
\AtBeginDocument{\nolinenumbers}
\let\linenumbers\relax

\usepackage{graphicx}
\usepackage{txfonts}
\usepackage{amsmath}
\usepackage[hidelinks]{hyperref}

\newcommand{\vc}{\boldsymbol{c}}
\newcommand{\vth}{\boldsymbol{\theta}}
\newcommand{\vy}{\boldsymbol{y}}
\newcommand{\mA}{\mathsf{A}}
\newcommand{\mF}{\mathsf{F}}
\newcommand{\mD}{\mathsf{D}}
\newcommand{\Rs}{R_\star}


\begin{document}

\title{Rapid computation of exoplanet transit posteriors by analytic marginalisation of limb darkening and importance sampling}

\titlerunning{Rapid transit posteriors}
\authorrunning{M. Hippke et al.}

\author{Michael Hippke\inst{1}
        \and
        Eric Agol\inst{2}
        \and
        Ren{\'e} Heller\inst{3}}

\institute{Sonneberg Observatory, Sternwartestr. 32, 96515 Sonneberg, Germany\\
           \email{michael@hippke.org}
           \and
           Astronomy Department and Virtual Planetary Laboratory, University of Washington, Seattle, WA 98195, USA\\
           \email{agol@uw.edu}
           \and
           Max-Planck-Institut f{\"u}r Sonnensystemforschung, Justus-von-Liebig-Weg 3, 37077 G{\"o}ttingen, Germany\\
           \email{heller@mps.mpg.de}}

\date{Received ; accepted }

\abstract
{Transit light curves are commonly fitted with the quadratic limb-darkening parametrisation of
\citet{Kipping2013}, which maps the unit square $(q_1,q_2)\in[0,1]^2$ onto the triangle of physical
coefficients. These coefficients often remain degenerate with the transit geometry, which can slow
posterior sampling.}
{We marginalise over the limb-darkening coefficients and the flux baseline so that importance sampling of the remaining transit parameters can replace Markov chain Monte Carlo (MCMC), accelerating exact posterior inference by one to two orders of magnitude.}
{The method combines three steps.
First, we write the quadratic intensity profile as a weighted sum of three Bernstein polynomials.
The light curve is linear in their coefficients, and a limb-darkened profile with a positive intensity requires them to be ordered, $0\le c_0\le c_1\le c_2$.
A flat prior on this region matches Kipping's prior up to a known weight, and the coefficients and the flux baseline are integrated out analytically, leaving a linear least-squares fit multiplied by the probability that the fitted coefficients are physical.
Second, with $a/\Rs$ reparametrised by the transit duration, the remaining five-dimensional posterior is nearly Gaussian except in the impact parameter $b$, along which we integrate over the other parameters on a grid.
Third, this profile of $b$ is the proposal of an importance sampler, split at the grazing boundary where needed.}
{The same construction applies to most other limb-darkening laws.
Across simulated transits and 100 space-based light curves, the importance sampler reproduces converged MCMC posteriors, requiring a median of 119 times fewer likelihood evaluations than conventional MCMC, of which marginalisation contributes a factor of 3.1.}
{Analytic marginalisation reduces a transit fit from eight to five
dimensions (or seven when the baseline is fixed) without loss of information and makes burn-in-free importance sampling reliable. The method is implemented in the open-source package \texttt{pizzetti}
(\url{https://github.com/hippke/pizzetti}).}


\maketitle

\section{Introduction}
\label{sec:intro}

Stellar limb darkening shapes every planetary transit light curve, coupling the stellar intensity profile
to the planet-to-star radius ratio $p=R_p/\Rs$, the impact parameter $b$, and the scaled semi-major axis
$a/\Rs$ \citep{Howarth2011,Csizmadia2013}. These degeneracies mean that fixing the limb-darkening
coefficients to stellar-atmosphere predictions \citep[e.g.][]{Claret2000} can bias the inferred transit
geometry \citep{Espinoza2015}, thus affecting the inferred radius ratio of the planet to the star. Standard practice therefore fits the coefficients freely under an
uninformative prior restricted to physically plausible intensity profiles. This commonly includes a restriction that the intensity profile should be darkened everywhere towards the limb, as this is characteristic of the stellar surface brightness for continuum emission in the optical and infrared.\footnote{This may be violated in emission lines and in the ultraviolet, where chromospheric emission can cause brightening towards the limb before reversing to darkening at the limb.} In an influential study,
\citet{Kipping2013} showed that for the quadratic, square-root, and logarithmic laws, these physical
conditions confine the two coefficients to a triangle corresponding to a uniform bivariate Dirichlet
prior. Mapping this triangle onto the unit square, $(q_1,q_2)\in[0,1]^2$, weakens mutual correlations and
samples the physical region with 100\% efficiency and completeness.

\begin{figure*}
\centering
\includegraphics{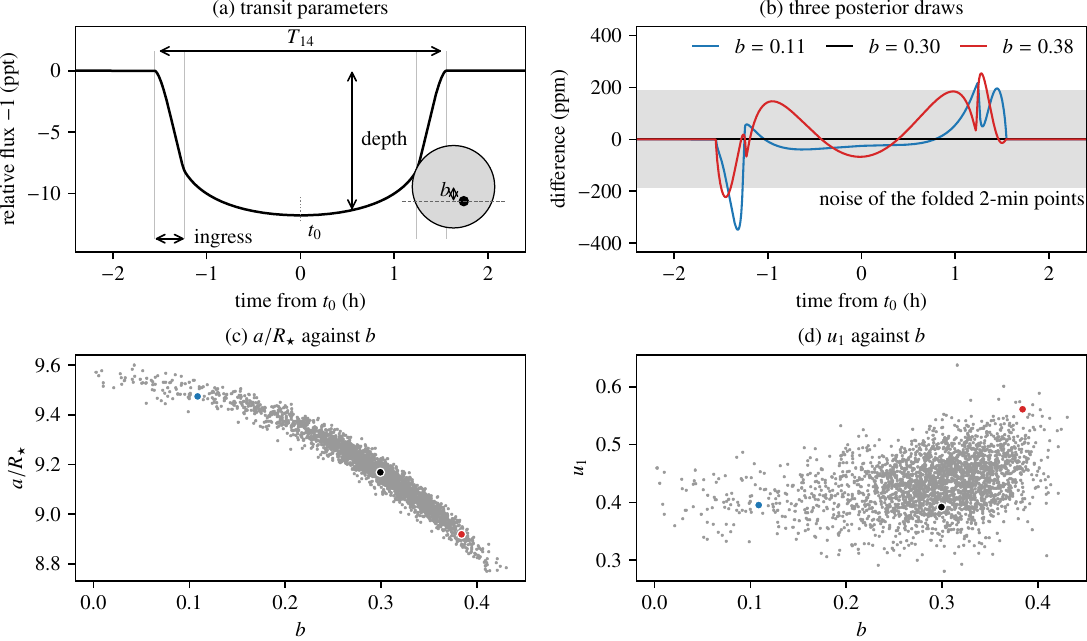}
\caption{Parameters of a transit and their trade-offs, for the simulated hot Jupiter of Sect.~\ref{sec:sim} ($p=0.10$, $a/\Rs=9.0$, $b=0.35$, $(u_1,u_2)=(0.40,0.25)$, seven transits at a 2\,min cadence with 500\,ppm noise).
(a) Noiseless light curve with the mid-transit time $t_0$, the total duration $T_{14}$ between first and fourth contact, the ingress duration, and the depth. The inset shows the stellar disk with the transit chord at the impact parameter $b$.
(b) Light curves of three posterior draws near the 2.5, 50, and 97.5\% quantiles of $b$, as differences from the median draw. The grey band shows the noise of one 2\,min point of the phase-folded data.
(c) $a/\Rs$ against $b$ and (d) the limb-darkening coefficient $u_1$ against $b$ for 3000 posterior draws (grey), with the three draws of panel (b) (coloured).
The three draws differ by 0.27 in $b$, 0.55 in $a/\Rs$, and 0.17 in $u_1$, while their light curves differ by less than the noise of one folded point except for a few minutes during ingress and egress.}
\label{fig:params}
\end{figure*}

Yet sampling limb darkening numerically alongside the transit geometry can carry a substantial
computational cost, especially if the limb-darkening coefficients are degenerate or poorly constrained. In a typical Markov chain Monte Carlo (MCMC) fit, only five of the seven sampled
parameters describe the transit geometry (Fig.~\ref{fig:params}a). The remaining two are the limb-darkening coefficients $(q_1,q_2)$, and adding an out-of-transit
baseline flux yields an eighth free parameter.
These extra parameters can correlate non-linearly with the parameters that describe the transit geometry, so that rather different parameter sets produce nearly the same light curve (Fig.~\ref{fig:params}b--d).
Ensemble samplers such as \texttt{emcee} \citep{GoodmanWeare2010,ForemanMackey2013} mix more slowly both when the posterior has non-linear correlations and as the dimensionality grows, so exploring the full parameter space can require markedly longer chains when the limb-darkening coefficients are not fixed.

The linear structure of a transit model offers an alternative to sampling. A transit light
curve is a linear function of the coefficients of any polynomial limb-darkening law
\citep{MandelAgol2002,Agol2020}, and linear parameters subject to Gaussian noise can be marginalised in
closed form \citep[e.g.][]{Sivia2006}, as in The~Joker \citep{PriceWhelan2017} and the linear
\texttt{starry} formalism \citep{Luger2019,Bartolic2021}. Those treatments, however, assume unconstrained
Gaussian priors. For the quadratic law, \citet[][their Appendix~A]{Eastman2013}, following an idea
conceived in 2009 by J.~Eastman and one of us (E.A.), expressed the flux as a linear combination of three
geometric basis functions and solved for the limb-darkening coefficients and baseline via linear $\chi^2$
minimisation at each trial geometry, substantially reducing the dimensionality of multi-band fits. That
approach, however, optimises the coefficients without physical bounds rather than marginalising over them,
and the authors caution that it can yield unphysical profiles at low signal-to-noise. Where
physical positivity or monotonicity is required, previous work has enforced it by
reparametrising and sampling the coefficients \citep{Bartolic2021} or by restricting them to a Dirichlet
simplex \citep{Kipping2013,Cassese2026}. While Kipping's non-linear map to $(q_1,q_2)$ is ideal for
direct Monte Carlo sampling, it renders the light curve non-linear in the sampled parameters and precludes
analytic integration. In transit searches, \citet{Kruse2019} computed the transit depth analytically as a linear amplitude at every trial epoch and duration, and \citet{Ivashtenko2026} recently marginalised the transit depth
analytically with a truncated Gaussian while enumerating the limb-darkening coefficients on a grid. To our
knowledge, an analytic marginalisation that integrates the limb-darkening coefficients and the baseline over the physical
limb-darkening region, rather than optimising them or enumerating them on a grid, has not previously been
derived.

In this paper, we derive such an analytic marginalisation and pair it with importance sampling to compute transit posteriors rapidly.
Starting from the physical triangle of \citet{Kipping2013}, we express the intensity profile in the Bernstein polynomial basis \citep{Bernstein1912,Farouki2012}, in which the light curve remains linear in the coefficients and the physical profiles form a polyhedral cone bounded by planes through the origin.
Integrating out the limb darkening and flux baseline over this cone leaves a smooth five-dimensional posterior in the transit geometry that, after replacing $a/\Rs$ by the transit duration, is nearly Gaussian in every parameter except the impact parameter.
We present an overview of the three-step method in Sect.~\ref{sec:overview}, derive the analytic marginalisation and its extension to other limb-darkening laws in Sect.~\ref{sec:marg}, construct the impact-parameter profile and stratified importance sampler in Sects.~\ref{sec:bprofile} and~\ref{sec:sampler}, and benchmark the method against MCMC, Hamiltonian Monte Carlo, and nested sampling on simulated transits and 100 Kepler, K2, TESS, and CHEOPS light curves in Sect.~\ref{sec:tests}.

\section{Overview of the method}
\label{sec:overview}

\subsection{The posterior integral}
\label{sec:integral}

A transit fit infers the transit geometry $\vth$, that is the mid-transit time $t_0$, the orbital period $P$, $p$, $a/\Rs$, and $b$, together with the eccentricity $e$ and the argument of periastron $\omega$ for an eccentric orbit (Fig.~\ref{fig:params}a).
It also infers the stellar intensity profile and the out-of-transit flux $f_0$.
For the quadratic law, we collect these into a vector $\vc$ of three linear coefficients (Sect.~\ref{sec:cone}).
For data $\vy$ with Gaussian errors, the joint posterior is
\begin{equation}
p(\vth,\vc\,|\,\vy) = \frac{\mathcal{L}(\vy\,|\,\vth,\vc)\,\pi(\vth)\,\pi(\vc)}{Z},
\label{eq:post}
\end{equation}
with the likelihood $\mathcal{L}$, the priors $\pi(\vth)$ and $\pi(\vc)$, and the evidence
\begin{equation}
Z = \int\!\!\int \mathcal{L}(\vy\,|\,\vth,\vc)\,\pi(\vth)\,\pi(\vc)\,d\vc\,d\vth .
\label{eq:evidence}
\end{equation}
Every result of the fit is an integral over this posterior.
Posterior means, credible intervals, and marginal distributions are expectations
\begin{equation}
\mathrm{E}[h] = \frac1Z\int\!\!\int h(\vth,\vc)\,\mathcal{L}(\vy\,|\,\vth,\vc)\,\pi(\vth)\,\pi(\vc)\,d\vc\,d\vth
\label{eq:expect}
\end{equation}
of suitable functions $h$, for example indicator functions for the quantiles.
We seek to evaluate these integrals rapidly at a prescribed accuracy.
A conventional fit estimates them with MCMC in all seven or eight dimensions of $(\vth,\vc)$, in which the geometry, the limb darkening, and the baseline are correlated (Fig.~\ref{fig:params}).

\begin{figure}[t]
\centering
\includegraphics{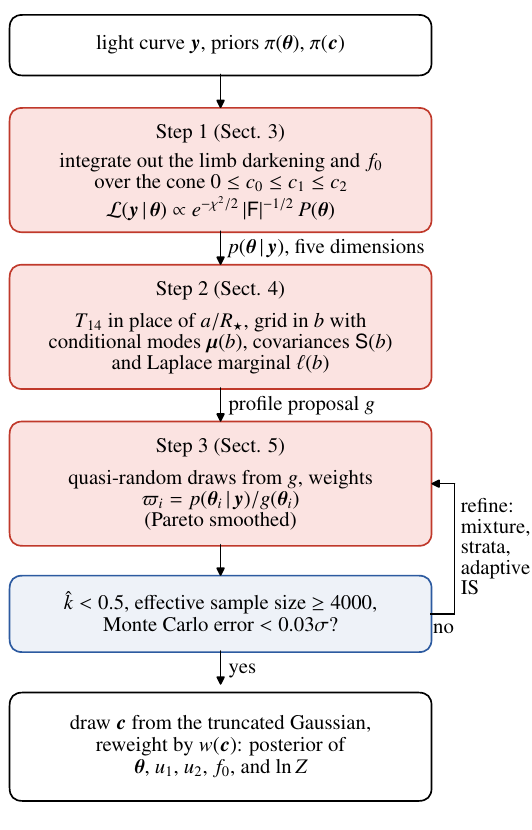}
\caption{Flow chart of the method (Sect.~\ref{sec:steps}). Step 1 integrates the limb-darkening coefficients and the baseline over the physical cone (Sect.~\ref{sec:marg}), step 2 builds a profile of the impact parameter with $T_{14}$ in place of $a/\Rs$ (Sect.~\ref{sec:bprofile}), and step 3 importance-samples the marginal posterior with this profile as the proposal (Sect.~\ref{sec:sampler}). If the diagnostics fail, the proposal is refined (Appendix~\ref{app:sampler}). The limb darkening, the baseline, and the evidence follow from the weighted draws.}
\label{fig:flowchart}
\end{figure}

\subsection{Three steps}
\label{sec:steps}

We evaluate Eq.~(\ref{eq:expect}) in three steps, shown in Fig.~\ref{fig:flowchart}.
\begin{enumerate}
\item \textbf{Analytic marginalisation of the limb darkening and the baseline (Sect.~\ref{sec:marg}).}
At fixed $\vth$, the model light curve is linear in $\vc$, and the likelihood is therefore a Gaussian function of $\vc$.
Its integral over the physical coefficients gives the marginal likelihood $\mathcal{L}(\vy\,|\,\vth)=\int\mathcal{L}(\vy\,|\,\vth,\vc)\,\pi(\vc)\,d\vc$ in closed form, up to a low-dimensional probability that we evaluate by quadrature.
The posterior $p(\vth\,|\,\vy)\propto\pi(\vth)\,\mathcal{L}(\vy\,|\,\vth)$ has three dimensions fewer than the conventional one, and the hard bounds on $(q_1,q_2)$ and the skewed distributions of the coefficients are gone.
\item \textbf{Integration along the impact parameter (Sect.~\ref{sec:bprofile}).}
After $a/\Rs$ is replaced by the transit duration $T_{14}$, which straightens the curved degeneracy between $a/\Rs$ and $b$, the marginal posterior is close to a Gaussian in all parameters except $b$.
On a grid in $b$, we find the conditional maximum and the conditional covariance of the other parameters $\vth'$, and integrate over $\vth'$ with a Laplace approximation.
This gives the marginal density of $b$ and the conditional distribution of $\vth'$ at each $b$.
\item \textbf{Importance sampling (Sect.~\ref{sec:sampler}).}
Draws from this profile proposal are weighted by the ratio of the marginal posterior to the proposal density, and the weighted draws estimate Eq.~(\ref{eq:expect}).
The first two steps leave a target close to the proposal, so the weights are nearly uniform, a few thousand independent draws suffice, and no burn-in is needed.
Where the posterior crosses the grazing boundary and changes its shape, the two sides are sampled separately.
Finally, the limb-darkening coefficients and $f_0$ are drawn from their conditional distribution at each weighted draw of $\vth$.
\end{enumerate}
Each step makes the posterior closer to a multivariate normal distribution.
On its own, each gives a modest gain.
Marginalisation reduces the cost of MCMC by a median factor of 3.1 on our benchmark (Sect.~\ref{sec:kepler}), and importance sampling of the conventional posterior is unreliable (Sect.~\ref{sec:profile}).
Combined, these steps leave a posterior well matched by a simple proposal, allowing importance sampling to replace MCMC with a median of 119 times fewer likelihood evaluations.

\section{Analytic marginalisation of limb darkening and baseline}
\label{sec:marg}

\subsection{The quadratic law and Kipping's triangle}

\begin{figure*}
\centering
\includegraphics{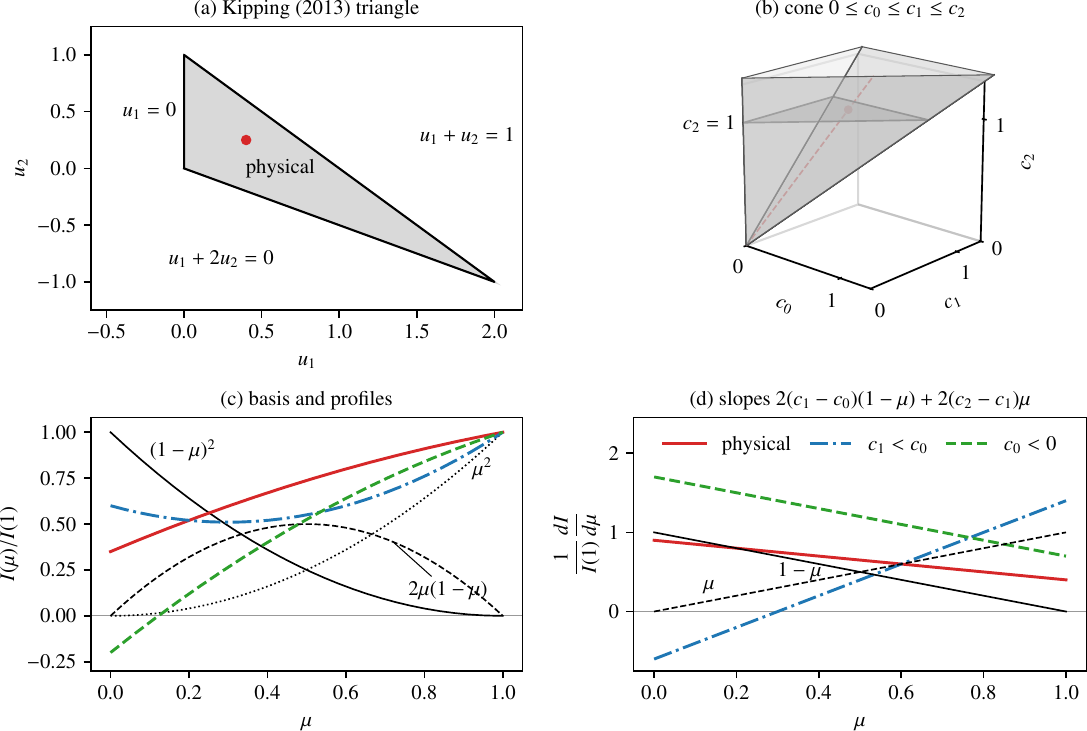}
\caption{Physical domain of the quadratic limb-darkening law. (a) Kipping's triangle in $(u_1,u_2)$
(shaded), defined by $u_1>0$, $u_1+u_2<1$, and $u_1+2u_2>0$. The red point marks $(u_1,u_2)=(0.40,0.25)$.
(b) In the unnormalised Bernstein coefficients $\vc=(c_0,c_1,c_2)$, the physical profiles form the polyhedral cone $0\le c_0\le c_1\le c_2$, bounded by the planes $c_0=0$, $c_0=c_1$, and $c_1=c_2$ through the origin.
Its cross-section at $c_2=1$ (dark grey) is a linear image of Kipping's triangle, equivalent up to a reflection to the $(v_1,v_2)$ simplex in Fig.~2 of \citet{Kipping2013}.
The red point and the dashed ray mark the profile of panel (a), $\vc=(0.35,0.80,1)$, and all its positive multiples.
(c) The three second-degree Bernstein basis polynomials (black) and three profiles $I(\mu)/I(1)$, the physical profile of panel (a) (solid red), a profile with $c_1<c_0$ that brightens towards the limb near $\mu=0$ (dash-dotted blue), and one with $c_0<0$ that is negative at the limb (dashed green).
(d) Slopes of the same profiles, first-degree Bernstein polynomials in the basis $1-\mu$ and $\mu$ (black) with the coefficients $2(c_1-c_0)$ and $2(c_2-c_1)$ (Eq.~\ref{eq:slope}).
The slope is non-negative everywhere if and only if both coefficients are non-negative, and a profile with a non-negative slope is positive everywhere if and only if $c_0\ge0$.}
\label{fig:geometry}
\end{figure*}

The quadratic limb-darkening law expresses the stellar specific intensity $I$ as a function of
$\mu=\cos\gamma$, the cosine of the angle between the line of sight and the surface normal, as
\begin{equation}
I(\mu)/I(1) = 1 - u_1(1-\mu) - u_2(1-\mu)^2 .
\label{eq:quad}
\end{equation}
Following \citet{Burke2007} and \citet{Kipping2013}, we call an intensity profile physical if it satisfies two conditions across the stellar disk, namely (A) the intensity is positive everywhere, $I(\mu)>0$, and (B) the
profile darkens monotonically from the disk centre ($\mu=1$) to the limb ($\mu=0$), $dI/d\mu\ge0$. Most stars are limb-darkened in this sense in the optical and infrared continuum (limb-brightened profiles are discussed in Sect.~\ref{sec:discussion}). For
the quadratic law, positivity requires $u_1+u_2<1$, while monotonic darkening requires $u_1>0$ and
$u_1+2u_2>0$. Together, these three linear inequalities confine $(u_1,u_2)$ to a triangle
(Fig.~\ref{fig:geometry}a).

\subsection{From Kipping's triangle to the Bernstein cone}
\label{sec:cone}

While the standard monomial basis $\{1,\mu,\mu^2\}$ is natural for Taylor expansions around a single point, polynomials on the closed interval $\mu\in[0,1]$ are more naturally expressed in the Bernstein basis \citep{Bernstein1912,Farouki2012}, which forms the mathematical foundation of B\'ezier curves in computer-aided design.
For a quadratic profile, the three basis polynomials are $B_0(\mu)=(1-\mu)^2$, $B_1(\mu)=2\mu(1-\mu)$, and $B_2(\mu)=\mu^2$, the three terms of the binomial identity $\left((1-\mu)+\mu\right)^2 = (1-\mu)^2 + 2\mu(1-\mu) + \mu^2 \equiv 1$ (Fig.~\ref{fig:geometry}c).
These polynomials (i) are non-negative on $[0,1]$, (ii) sum to unity at every $\mu$, (iii) peak at $\mu=0$, $\mu=\tfrac12$, and $\mu=1$, respectively, and (iv) each integrate to $\tfrac13$ over $\mu\in[0,1]$.
Expanding Eq.~(\ref{eq:quad}) in this basis and multiplying by the central intensity $I(1)$ gives
\begin{align}
I(\mu) &= c_0\,(1-\mu)^2 + c_1\,2\mu(1-\mu) + c_2\,\mu^2, \label{eq:bern}\\
c_0 &= I(1)\,(1-u_1-u_2), \quad c_1 = I(1)\,(1-\tfrac{1}{2}u_1), \quad c_2 = I(1). \nonumber
\end{align}
Here, the coefficients $\vc=(c_0,c_1,c_2)$ act as control points of the intensity profile with direct physical interpretations.
The first, $c_0=I(0)$, is the intensity at the limb, and the last, $c_2=I(1)$, the intensity at the disk centre.
The slope of the profile is itself a first-degree Bernstein polynomial whose two coefficients are the differences between adjacent control points,
\begin{equation}
\frac{dI}{d\mu} = 2(c_1-c_0)\,(1-\mu) + 2(c_2-c_1)\,\mu ,
\label{eq:slope}
\end{equation}
so that these differences set the slopes at the limb and at the disk centre (Fig.~\ref{fig:geometry}d).
The two basis functions $1-\mu$ and $\mu$ of Eq.~(\ref{eq:slope}) are non-negative on $[0,1]$, so the slope is non-negative everywhere on $[0,1]$ if and only if it is non-negative at both endpoints, requiring $c_0\le c_1\le c_2$.
Thus, a profile that darkens monotonically towards the limb is positive everywhere on $[0,1]$ if and only if it is positive at the limb, that is $c_0\ge0$.
Consequently, the physical conditions are strictly equivalent to the coefficient ordering
\begin{equation}
\mathcal{C} = \{\vc:\; 0\le c_0\le c_1\le c_2\} .
\label{eq:cone}
\end{equation}
The set $\mathcal{C}$ is a polyhedral cone, bounded by the three planes $c_0=0$ (zero intensity at the limb), $c_0=c_1$ (zero slope at the limb), and $c_1=c_2$ (zero slope at the disk centre), which all pass through the origin (Fig.~\ref{fig:geometry}b).
Scaling a physical profile by any positive factor keeps it physical, which is what makes the region a cone.
Geometrically, $\mathcal{C}$ is an infinite pyramid with a triangular cross-section and its apex at the origin, and we use the term cone in the sense of convex analysis, where the cross-section need not be circular.
Its cross-section at $c_2=1$ is the triangle $0\le c_0/c_2\le c_1/c_2\le1$ of normalised profiles, and substituting Eq.~(\ref{eq:bern}) into it recovers the three conditions $u_1+u_2\le1$, $u_1+2u_2\ge0$, and $u_1\ge0$.
Up to a reflection, $(c_0,c_2-c_1)/c_2$ coincides with the intermediate triangle coordinates $(v_2,v_1)=(1-u_1-u_2,\tfrac12 u_1)$ of \citet{Kipping2013} (his Eqs.~9--10 and Fig.~2), and the three non-negative steps $(c_0,c_1-c_0,c_2-c_1)/c_2=(v_2,1-v_1-v_2,v_1)$ form his bivariate Dirichlet simplex.

From this common simplex, our approach diverges from \citet{Kipping2013}.
Kipping sought a general-purpose reparametrisation of the normalised profile ($I(1)=1$) for direct Monte Carlo sampling and therefore mapped the triangle non-linearly onto the unit square $(q_1,q_2)\in[0,1]^2$ via $(v_1,v_2)=(\sqrt{q_1}q_2,1-\sqrt{q_1})$.
For transit light curves, however, the forward model is linear in the stellar surface brightness.
To preserve and exploit this linearity, we keep the unnormalised coefficients $\vc$, in which the light curve is linear (Sect.~\ref{sec:linear}), and their physical region is the whole cone $\mathcal{C}$ rather than its cross-section.

\subsection{Linearity of the light curve in the Bernstein coefficients}
\label{sec:linear}

\begin{figure*}
\centering
\includegraphics[width=\textwidth]{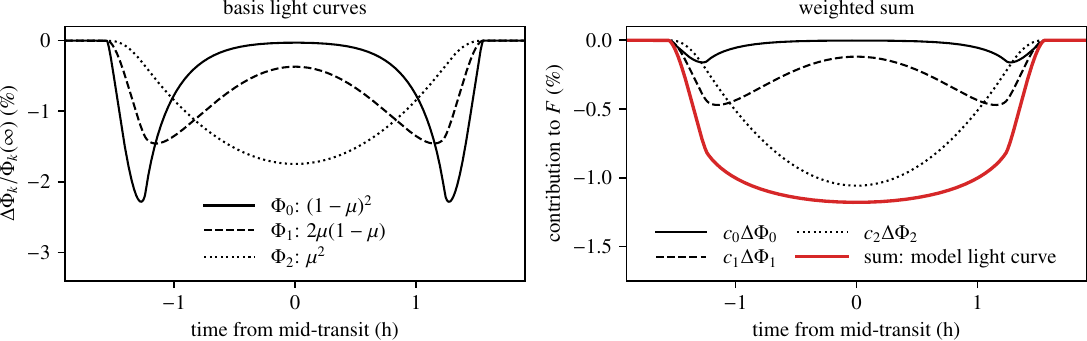}
\caption{Decomposition of a transit light curve into Bernstein basis light curves for the simulated hot
Jupiter of Sect.~\ref{sec:sim} ($p=0.10$, $a/\Rs=9$, $b=0.35$). Left: relative flux deficit
$\Delta\Phi_k(t)=\Phi_k(t)-\Phi_k(\infty)$ of each basis star. The limb-peaked profile $(1-\mu)^2$ dims
primarily during ingress and egress, whereas the centre-peaked profile $\mu^2$ dims most near mid-transit.
These distinct morphologies are what allow the data to constrain the limb-darkening coefficients. Right: the
basis deficits weighted by $\vc=(0.42,0.97,1.21)$, corresponding to the profile $(u_1,u_2)=(0.40,0.25)$ of
Fig.~\ref{fig:geometry}, scaled to unit out-of-transit flux, $f_0=(c_0+2c_1+3c_2)/6=1$. Their sum (solid red curve) yields
the full transit model of Eq.~(\ref{eq:linear}).}
\label{fig:basis}
\end{figure*}

The observed stellar flux is the integral of $I(\mu)$ over the visible portion of the stellar disk, so an intensity profile that is linear in $\vc$ produces a transit light curve that is likewise linear
in $\vc$ \citep{MandelAgol2002,Agol2020}. Explicitly, denoting the three second-degree Bernstein basis
polynomials by $B_k(\mu)$ and measuring lengths in units of $\Rs$, we have
\begin{align}
F(t) &= \frac1\pi\int_{\rm visible} I(\mu)\,dA = \sum_{k=0}^{2} c_k\,\Phi_k(t), \label{eq:fluxsum}\\
\Phi_k(t) &= \frac1\pi\int_{\rm visible} B_k(\mu)\,dA . \nonumber
\end{align}
Each $\Phi_k(t)$ represents the transit light curve of a hypothetical star with surface-brightness
profile $B_k(\mu)$. Any quadratic limb-darkened star is a non-negative linear combination of these
three basis stars, so its light curve is the same weighted sum of their basis light curves
(Fig.~\ref{fig:basis}). The coefficients $\vc$ act purely as linear weights, while all non-linear dependence
on the transit geometry is isolated in the $\Phi_k(t)$. Specifically, for a planet with radius ratio $p$ at projected
separation $z(t)$, the fluxes blocked from the monomial profiles $1$, $\mu$, and $\mu^2$ (in units of
$\pi\Rs^2$) are given by the three limb-darkening-independent functions $\lambda_e$, $\lambda_d$, and
$\lambda_e-\eta_d$ of \citet{MandelAgol2002} (where our $\lambda_d$ includes their step-function term
$\tfrac23\Theta(p-z)$, so that the blocked flux from $I(\mu)=1-u_1(1-\mu)-u_2(1-\mu)^2$ is
$(1-u_1-2u_2)\lambda_e+(u_1+2u_2)\lambda_d+u_2\eta_d$), which depend solely on $z$ and $p$.
Expanding $B_0(\mu)=1-2\mu+\mu^2$, $B_1(\mu)=2\mu-2\mu^2$, and $B_2(\mu)=\mu^2$ in the monomials and
subtracting the blocked fluxes from the unocculted disk integrals $(\tfrac16,\tfrac13,\tfrac12)$ yields the
visible flux of each Bernstein basis component,
\begin{align}
\Phi_0 &= \tfrac16 - (2\lambda_e - 2\lambda_d - \eta_d), \nonumber\\
\Phi_1 &= \tfrac13 - 2(\lambda_d - \lambda_e + \eta_d), \label{eq:basis}\\
\Phi_2 &= \tfrac12 - (\lambda_e - \eta_d) . \nonumber
\end{align}
Collecting the geometric parameters into $\vth$ (Sect.~\ref{sec:integral}), the model light curve at times $t_i$ is the matrix--vector product
\begin{equation}
\boldsymbol{m}(\vth,\vc) = \mA(\vth)\,\vc, \qquad A_{ik} = \Phi_k\big(z(t_i;\vth),p\big).
\label{eq:linear}
\end{equation}
This linear relation holds exactly, including the absolute flux scale. The out-of-transit baseline flux, $f_0=\vc\cdot(\tfrac16,\tfrac13,\tfrac12)$, is itself a linear combination of $\vc$, so fitting a free baseline requires no additional parameter. Rather than being normalised away beforehand,
$f_0$ is marginalised jointly with the limb darkening as an implicit free parameter, and its full posterior
distribution is recovered in Sect.~\ref{sec:recover}. Moreover, integrating over finite exposure
times \citep{Kipping2010} simply averages the rows of $\mA(\vth)$ and therefore preserves exact linearity
in $\vc$.

\subsection{Marginal likelihood}
\label{sec:likelihood}

To integrate over the physical region, we adopt a flat prior on $\vc$ restricted to the cone $\mathcal{C}$.
This prior equals the standard prior of \citet{Kipping2013}, uniform in $(q_1,q_2)$, combined with a flat prior on $f_0$, up to the known weight
\begin{equation}
w(\vc) = \frac{f_0}{c_2^3}, \qquad f_0 = \tfrac16 c_0 + \tfrac13 c_1 + \tfrac12 c_2 ,
\label{eq:weight}
\end{equation}
which we apply afterwards to the posterior draws (Sect.~\ref{sec:recover}, derivation in Appendix~\ref{app:kipping}).

For Gaussian measurement errors with covariance matrix $\Sigma$ (white noise in our tests), the linear
model $\boldsymbol{m}=\mA\vc$ has Fisher information matrix $\mF=\mA^{\mathsf T}\Sigma^{-1}\mA$ and
unconstrained least-squares solution $\hat{\vc}=\mF^{-1}\mA^{\mathsf T}\Sigma^{-1}\vy$. The
model is linear in $\vc$, so the $\chi^2$ misfit is quadratic in $\vc$. Completing the square around
$\hat{\vc}$ (where the linear cross-term vanishes by the normal equations) yields
\begin{equation}
\chi^2(\vth,\vc) = \chi^2(\vth,\hat{\vc}) + (\vc-\hat{\vc})^{\mathsf T}\mF(\vth)\,(\vc-\hat{\vc}) .
\label{eq:square}
\end{equation}
The first term is the misfit at the least-squares solution $\hat{\vc}(\vth)$ and does not depend on $\vc$, while the second is quadratic in $\vc$.
Over all of coefficient space, the Gaussian $\exp[-\tfrac12(\vc-\hat{\vc})^{\mathsf T}\mF(\vc-\hat{\vc})]$ integrates to $(2\pi)^{3/2}|\mF|^{-1/2}$. Integrating the
Gaussian likelihood $\mathcal{L}(\vy\,|\,\vth,\vc)$ over the cone $\mathcal{C}$ yields the marginal
likelihood
\begin{equation}
\int_{\mathcal{C}} \mathcal{L}(\vy\,|\,\vth,\vc)\,d^3c \;\propto\;
e^{-\chi^2(\vth,\hat{\vc})/2}\;|\mF(\vth)|^{-1/2}\;P(\vth),
\label{eq:marg}
\end{equation}
where $P(\vth)$ is the fraction of the
unconstrained Gaussian posterior $\mathcal{N}(\hat{\vc},\mF^{-1})$ that lies inside the physical cone.
To evaluate $P(\vth)$, we rewrite the cone ordering $0\le c_0\le c_1\le c_2$ in terms of the non-negative
steps $\boldsymbol{\delta}=(c_0,\,c_1-c_0,\,c_2-c_1)=\mD\vc\ge0$ via the difference matrix
\begin{equation}
\mD = \begin{pmatrix} 1&0&0\\ -1&1&0\\ 0&-1&1 \end{pmatrix}.
\end{equation}
As a linear transformation of $\vc$, $\boldsymbol{\delta}$ follows a trivariate normal distribution,
and the three-dimensional cone integral reduces exactly to the probability that $\boldsymbol{\delta}$ lies in the positive orthant $\boldsymbol{\delta}\ge0$ (the three-dimensional analogue of a quadrant, reducing to a quadrant probability for the linear and power-2 laws).
This orthant probability reads
\begin{equation}
P(\vth) = \Pr\!\left[\boldsymbol{\delta}\ge 0\right], \qquad
\boldsymbol{\delta}\sim\mathcal{N}\!\left(\mD\hat{\vc},\;\mD\,\mF^{-1}\mD^{\mathsf T}\right),
\end{equation}
where $\boldsymbol{\delta}=\mD\vc=c_2(v_2,1-v_1-v_2,v_1)$ are the unnormalised Dirichlet coordinates.

While this reduction is exact, $P(\vth)$ cannot in general be written in terms of elementary
functions. If the covariance matrix $\mD\mF^{-1}\mD^{\mathsf T}$ were diagonal with variances $\sigma_k^2$
and mean $\bar{\boldsymbol{\delta}}=\mD\hat{\vc}$, the orthant probability would factorise into univariate standard
normal cumulative distribution functions, $P=\prod_k\Psi(\bar\delta_k/\sigma_k)$ with
$\Psi(x)=\tfrac12[1+\mathrm{erf}(x/\sqrt2)]$, as holds trivially for the single positivity constraint of the
uniform law. For two- and higher-parameter laws, however, the steps $\boldsymbol{\delta}$ are strongly correlated,
both because adjacent steps share a coefficient and because the basis light curves are nearly collinear,
and no elementary closed form exists for the orthant probability of a correlated multivariate normal
distribution with non-zero mean. Our evaluation of the marginal likelihood is therefore semi-analytic. The first two factors in
Eq.~(\ref{eq:marg}) are algebraic, whereas $P(\vth)$ is a low-dimensional integral of error functions
evaluated by deterministic quadrature (Appendix~\ref{app:orthant}).
In this sense, the marginalisation is exact. Beyond Gaussian measurement errors, Eq.~(\ref{eq:marg}) involves no approximation apart from the numerical evaluation of $P(\vth)$, which we compute to better than $10^{-4}$ nats (see below).
The exceptions are the informative priors of Sect.~\ref{sec:ext}, which are linearised, and the four-parameter nonlinear law, whose $P(\vth)$ is a quasi-Monte Carlo integral (Sect.~\ref{sec:nonlinear}).

Each factor in Eq.~(\ref{eq:marg}) has a direct geometric meaning. The first factor measures the goodness
of fit of the best unconstrained quadratic profile (corresponding to the unconstrained linear fit of
\citealt{Eastman2013}), the second measures the volume of coefficient space
compatible with the data, and the third gives the fraction of that volume occupied by physical profiles.
When the data constrain the limb darkening well, $\hat{\vc}$ lies deep inside the cone and $P(\vth)\to1$,
so that this formula recovers the standard marginalisation of unconstrained linear parameters \citep{PriceWhelan2017}.
Conversely, when the data alone would admit unphysical profiles, $P(\vth)<1$ smoothly penalises those
geometries. The resulting marginal posterior over the transit geometry,
$p(\vth\,|\,\vy)\propto\pi(\vth)\int_{\mathcal{C}}\mathcal{L}\,d^3c$, depends only on the (typically
five) geometric parameters $\vth$, without losing any limb-darkening information.

To evaluate Eq.~(\ref{eq:marg}) accurately at all transit depths, one numerical detail requires care. In
the raw Bernstein basis, all three basis light curves equal their constant disk integrals out of transit,
while the limb-darkening information enters only through the in-transit flux deficits of order $p^2$. As a result, the condition number of $\mF$ grows as $p^{-4}$ for shallow transits. We eliminate this
ill-conditioning by solving the least-squares problem in the coordinates $(f_0,c_1,c_2)$, where
$f_0=(c_0+2c_1+3c_2)/6$ is the unocculted flux. In these coordinates, the basis light curves of $c_1$ and
$c_2$ vanish identically out of transit, and a Cholesky factorisation of the column-scaled matrix $\mF$
remains accurate down to $p\to0$. We evaluate the orthant probability $P(\vth)$ using fixed 12-point
Gauss--Legendre quadrature in one of two complementary formulations (detailed in
Appendix~\ref{app:orthant}). In general, we integrate analytically in
$f_0$ along rays $\vc=f_0\,\boldsymbol{v}$ and numerically over the triangular cross-section at $f_0=1$, which
also covers shallow or grazing transits with $b>1-p$, where the planet probes only the stellar limb. Where the
unconstrained Gaussian lies far inside the cone and $P(\vth)\to1$, we instead apply the cheaper
separation-of-variables transformation of \citet{Genz1992}. To
preserve exact smoothness across the transition between the two regimes, we blend their log-probabilities
with a smooth sigmoidal weight as the smallest constraint margin grows from 4.5 to 6 posterior standard deviations.
This hybrid scheme yields a
marginal log-likelihood that is deterministic and smooth in $\vth$, as required by gradient- and Hessian-based samplers, and matches an arbitrary-precision reference to better than $10^{-4}$ nats
from deep transits down to $p\to0$, including the posterior draws of all light curves of Sect.~\ref{sec:kepler}.

\subsection{Recovering the limb-darkening posterior}
\label{sec:recover}

\begin{table*}
\caption{Physical domains of common limb-darkening laws.}
\label{tab:laws}
\centering
\begin{tabular}{llccl}
\hline\hline
Law & $I(\mu)/I(1)$ & $K$ & Physical domain & Notes \\
\hline
uniform & $1$ & 1 & $c_0>0$ & Gaussian integral only \\
linear & $1-u(1-\mu)$ & 2 & $0\le u\le1$ & 2-D cone \\
quadratic & $1-u_1(1-\mu)-u_2(1-\mu)^2$ & 3 & $0\le c_0\le c_1\le c_2$ & Eq.~(\ref{eq:cone}) \\
square-root & $1-c(1-\mu)-d(1-\sqrt\mu)$ & 3 & $0\le c_0\le c_1\le c_2$ (in $\sqrt\mu$) & identical cone \\
logarithmic & $1-u_1(1-\mu)-u_2\,\mu\ln\mu$ & 3 & $0\le u_2\le u_1\le1$ & needs $\mu\ln\mu$ occultation \\
power-2 & $1-c(1-\mu^\alpha)$ & 2 & $0\le c\le1$ & $\alpha$ sampled \\
nonlinear & $1-\sum_{k=1}^4 a_k(1-\mu^{k/2})$ & 5 & curved convex cone & Sect.~\ref{sec:nonlinear} \\
three-parameter & $1-\sum_{k=2}^4 a_k(1-\mu^{k/2})$ & 4 & curved convex cone & nonlinear law with $a_1=0$ \\
exponential & $1-g(1-\mu)-h/(1-e^\mu)$ & 3 & unbounded & diverges at the limb \\
\hline
\end{tabular}
\tablefoot{$K$: number of linear coefficients (including the flux scale).}
\end{table*}

Marginalising $\vc$ exactly does not discard the limb darkening. Given each posterior sample of the
transit geometry $\vth$, the conditional posterior of $\vc$ is the multivariate Gaussian
$\mathcal{N}(\hat{\vc},\mF^{-1})$ truncated to the cone $\mathcal{C}$. From this truncated Gaussian, we
draw one vector $\vc$ per geometric sample using rejection sampling (with a Gibbs-sampling fallback deep
in the tails), transform each draw to $(u_1,u_2)$ or $(q_1,q_2)$ alongside $f_0$, and resample the joint
draws $(\vth,u_1,u_2,f_0)$ with the importance weights $w(\vc)$ of Eq.~(\ref{eq:weight}). Each pair $(\vth,\vc)$ is drawn from the joint cone posterior $p_{\rm cone}(\vth,\vc\,|\,\vy)$, so weighting the joint draws by $w(\vc)$ targets the product $p_{\rm cone}(\vth,\vc\,|\,\vy)\,w(\vc)$, whose marginal over
$\vc$ is $\int_{\mathcal{C}} p_{\rm cone}(\vth,\vc\,|\,\vy)\,w(\vc)\,d^3c$. A single conditional draw of
$\vc$ per geometric sample therefore simultaneously adjusts the marginal distribution of $\vth$ and the
conditional distribution of $(u_1,u_2,f_0)$ without bias, yielding the exact same joint posterior as a
conventional fit under Kipping's prior with a free baseline.

\subsection{Generalisation to other limb-darkening laws}
\label{sec:laws}

\begin{figure*}
\centering
\includegraphics[width=\textwidth]{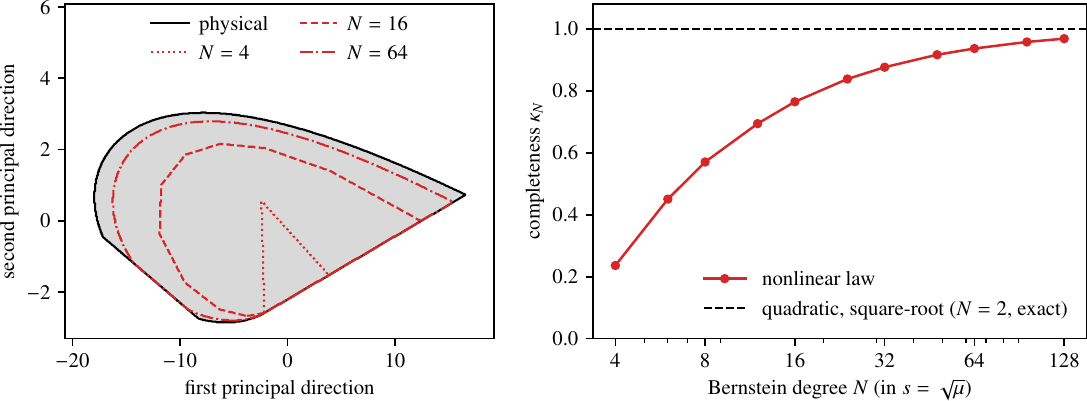}
\caption{Physical domain of the four-parameter nonlinear law. Left: two-dimensional slice through the
centroid of the normalised physical region along its two leading principal directions (grey shaded with
solid black boundary, exact), compared with the polyhedral inner approximations defined by ordered
Bernstein coefficients in $s=\sqrt\mu$ of degree $N=4$ (red dotted), $N=16$ (red dashed), and $N=64$
(red dash-dotted). Right: completeness $\kappa_N$ of the inner approximation, that is, the fraction of uniformly distributed physical profiles that it captures, as a function of the Bernstein degree $N$
(red curve), compared with the quadratic and square-root laws (black dashed line, where the native degree
$N=2$ is already exact).}
\label{fig:nonlinear}
\end{figure*}

\subsubsection{Endpoint criterion for polyhedral cones}

The cone geometry of Sect.~\ref{sec:cone} is not specific to the quadratic law. For any limb-darkening
law that is linear in its $K$ coefficients, $I(\mu)=\sum_{k=1}^K c_k\,\phi_k(\mu)$, the transit light curve
remains linear in $\vc$ as in Eq.~(\ref{eq:linear}) \citep[see][for polynomial bases]{Agol2020}, and the
physicality conditions $I(\mu)>0$ and $dI/d\mu\ge0$ at each $\mu\in[0,1]$ define homogeneous linear
inequalities in $\vc$ whose boundary hyperplanes pass through the origin. The intersection of these
half-spaces over all $\mu\in[0,1]$ is therefore always a closed convex cone, whose boundary is curved in
general because each value of $\mu$ imposes a distinct tangent plane.

The cone simplifies to a flat-sided (polyhedral) cone whenever physicality across the entire disk is
governed solely by the two endpoints, $\mu=0$ and $\mu=1$. This occurs if, in some coordinate $s(\mu)$
that increases monotonically from $s(0)=0$ to $s(1)=1$, the slope $dI/ds$ is itself a monotonic function
of $s$ for every coefficient vector $\vc$. A monotonic slope cannot have an interior minimum, so $dI/ds$ is non-negative everywhere on $[0,1]$ if and only if it is non-negative at both endpoints. In turn, a monotonically darkening profile is positive everywhere on $[0,1]$ if and only if it is positive
at the limb. Under this condition, the physical domain reduces to the polyhedral cone
\begin{equation}
I(0)\ge0, \qquad \frac{dI}{ds}\Big|_{s=0}\ge0, \qquad \frac{dI}{ds}\Big|_{s=1}\ge0,
\label{eq:endpoint}
\end{equation}
bounded by just three planes through the origin (or two for $K=2$, where the two slope conditions
coincide). For every such law, the marginal likelihood of Eq.~(\ref{eq:marg}) holds directly
with a law-specific difference matrix $\mD$ and a $K$-variate normal orthant probability.

Across all linear limb-darkening laws, we adopt the same prior principle, namely \emph{a flat prior in the law's
linear coefficients over its physical cone, reweighted by Eq.~(\ref{eq:weight}) to match a flat prior on
the normalised shape parameters and the out-of-transit flux}. For the quadratic, square-root, and
logarithmic laws, this specification recovers the uniform-triangle priors of \citet{Kipping2013}. For the remaining laws, it provides their natural generalisation.

\subsubsection{Laws with polyhedral cones}

Table~\ref{tab:laws} summarises how Eq.~(\ref{eq:endpoint}) applies to the common limb-darkening laws.
The \emph{linear} law is the special case of the quadratic law with $u_2=0$. In the degree-one Bernstein
basis $(1-\mu,\mu)$, its physical domain is the two-dimensional cone $0\le c_0\le c_1$. The
\emph{square-root} law \citep{DiazCordoves1992}, $I/I(1)=1-c(1-\mu)-d(1-\sqrt\mu)$, is a quadratic
polynomial in the monotonic variable $s=\sqrt\mu$,
\begin{equation}
I/I(1) = (1-c-d) + d\,s + c\,s^2 .
\end{equation}
Expanding this quadratic in the second-degree Bernstein basis in $s$ yields control points
proportional to $(1-c-d,\,1-c-d/2,\,1)$. Applying Eq.~(\ref{eq:endpoint}) to them gives the ordering $0\le c_0\le c_1\le c_2$, which is identical to the three physicality conditions derived by
\citet{Kipping2013} ($c+d<1$, $d>0$, and $2c+d>0$ in his Sect.~4.2). Consequently, the square-root law
shares the exact same cone and trivariate orthant probability as the quadratic law. Only the basis light curves (which include $\mu^{1/2}$) and the unocculted disk integrals of the basis functions,
$(\tfrac1{15},\tfrac4{15},\tfrac23)$, differ.

The \emph{logarithmic} law \citep{Klinglesmith1970}, $I/I(1)=1-u_1(1-\mu)-u_2\,\mu\ln\mu$, has slope
$d[I/I(1)]/d\mu = u_1-u_2(1+\ln\mu)$, which is monotonic in $\mu$. Applying Eq.~(\ref{eq:endpoint})
yields $0\le u_2\le u_1\le1$, recovering the boundary conditions and Dirichlet simplex of
\citet{Kipping2013} (his Sect.~4.3). The basis profile $\mu\ln\mu$ is not a power of $\mu$, however, so evaluating its design matrix requires a dedicated occultation integral. The \emph{power-2} law
\citep{Hestroffer1997,Maxted2018}, $I/I(1)=1-c(1-\mu^\alpha)$, is linear in $c$ and in the overall flux
scale at any fixed exponent $\alpha>0$. Its physical domain $0\le c\le1$ forms a two-dimensional cone that
can be marginalised exactly while $\alpha$ is sampled alongside the transit geometry. Finally,
following \citet{Kipping2013} (his Sect.~4.4), we exclude the \emph{exponential} law
\citep{ClaretHauschildt2003}, whose $(1-e^{\mu})^{-1}$ term diverges at the limb and yields an unbounded
parameter domain.

\subsubsection{Curved cones and the four-parameter nonlinear law}
\label{sec:nonlinear}

Among the laws in Table~\ref{tab:laws}, only the four-parameter nonlinear law of \citet{Claret2000} and its three-parameter special case have a
curved physical cone. This law is a quartic polynomial in $s=\sqrt\mu$, so its slope $dI/ds$ is a
cubic in $s$ that can dip below zero inside $(0,1)$ even when it is positive at both endpoints. The
endpoint conditions of Eq.~(\ref{eq:endpoint}) are therefore necessary but not sufficient, and the
resulting physical cone has a curved boundary (Fig.~\ref{fig:nonlinear}, left). One way to approximate
this curved cone from the inside is to express the quartic in a higher-degree Bernstein basis of degree
$N\ge4$ in $s$, consisting of the $N+1$ polynomials $\binom{N}{k}s^k(1-s)^{N-k}$. These basis polynomials are non-negative and peak sequentially across $[0,1]$, so any profile with monotonically ordered
Bernstein coefficients $0\le c_0\le c_1\le\dots\le c_N$ is guaranteed to be positive and monotonically
darkening, and increasing $N$ enlarges this polyhedral inner cone towards the full physical domain
\citep{Farouki2012}. However, its completeness $\kappa_N$, the fraction of the physical prior volume captured \citep{Kipping2013}, converges only slowly. Uniform hit-and-run sampling \citep{SmithLovasz1986} of
the exact physical domain shows that ordered Bernstein coefficients capture $\kappa_N=24\%$ of physical
profiles at the native degree $N=4$, 77\% at $N=16$, and 94\% at $N=64$ (Fig.~\ref{fig:nonlinear},
right), while each increase in $N$ requires a higher-dimensional orthant integral. (Restricted polyhedral
families of this kind have similarly been used for cubic laws by \citealt{Kipping2016} and
\citealt{Cassese2026}, which likewise cover only a subset of the physical domain.)

To avoid both incomplete prior coverage and high-dimensional orthant integrals, we can instead bypass the
curved-cone integral via importance sampling. Without the physicality constraint, marginalising the five
linear coefficients reduces to the standard unconstrained Gaussian integral ($P(\vth)=1$ in
Eq.~\ref{eq:marg}), and physicality is enforced afterwards on joint posterior draws of $(\vth,\vc)$. Each draw receives weight one if its quartic profile satisfies $I(s)>0$ and $dI/ds\ge0$ on $[0,1]$, and weight
zero otherwise. Checking whether a cubic derivative and a quartic polynomial are non-negative on $[0,1]$
is both exact and computationally negligible, and because the binary weights act on joint draws, they
simultaneously yield the exact marginal posterior over the transit geometry $\vth$. The sampling efficiency of this route equals the fraction of the unconstrained posterior that lies inside the physical cone, and on real light curves this fraction is small, since the data constrain the four coefficients only weakly.

We therefore compute the probability $P(\vth)$ of the curved region directly and keep it in the marginal likelihood, as for the polyhedral laws. Along the largest-variance eigenvector of $\mF^{-1}$, a line of coefficients meets the convex region in an interval whose bounds follow from the minimum of the cubic derivative, so that its contribution is a difference of two normal distribution functions. The other four directions are integrated with 256 fixed scrambled Sobol points, which keeps $P(\vth)$ deterministic and smooth in the geometry. The coefficients are then drawn from the truncated Gaussian by rejection.

The three-parameter law of \citet{Sing2009}, $I/I(1)=1-\sum_{k=2}^4 a_k(1-\mu^{k/2})$, is the nonlinear law with $a_1=0$.
\citet{Espinoza2016} found that it retrieves the transit parameters with a lower mean-square error than the quadratic law in many configurations, in particular at high photometric precision.
Its slope $dI/ds = s\,(2a_2+3a_3 s+4a_4 s^2)$ is $s$ times a quadratic in $s$, which can be negative inside $(0,1)$ while it is positive at both endpoints.
Its physical domain therefore also forms a curved cone, of one dimension fewer, to which the line integration above applies directly.
It is not yet implemented in \texttt{pizzetti}.

\subsection{Extensions to multi-band fits, detrending, and informative priors}
\label{sec:ext}

The same linear framework extends naturally to three common observational settings.
\begin{enumerate}
\item \emph{Multi-band light curves:} Observations in multiple photometric bands share a common transit
geometry $\vth$ while having independent, band-specific limb darkening. Their marginal log-likelihoods
therefore simply sum, keeping the sampled dimension equal to that of a single band regardless of the
number of passbands.
\item \emph{Linear nuisance parameters:} Additional linear parameters, such as per-transit baseline
offsets, polynomial detrending coefficients, or instrumental cotrending basis vectors, can be marginalised analytically alongside $\vc$. Since these nuisance parameters are unconstrained, they are
integrated out first via standard Gaussian elimination (the Schur complement), leaving the cone
constraint $P(\vth)$ to act only on the three limb-darkening coefficients $\vc$. Strictly, exact
linearity requires an additive baseline model. A multiplicative trend renders the forward model bilinear in
the detrending and limb-darkening coefficients, so the additive formulation serves as a first-order
approximation valid whenever the product of the trend amplitude and the transit depth is smaller than the
photometric noise. Any constant basis function must be omitted to avoid degeneracy with $f_0$, and
non-linear trend parameters (such as an exponential ramp timescale) must be sampled alongside $\vth$ while
their linear amplitudes are marginalised. Joint polynomial detrending of this form is not yet implemented in
\texttt{pizzetti}, whereas an additive Gaussian process fitted together with the transit is (Sect.~\ref{sec:gp}).
\item \emph{Informative priors:} Stellar-atmosphere predictions are often applied as a Gaussian prior on
$(u_1,u_2)$, which corresponds to a Gaussian prior on the ratios $(c_0/c_2,c_1/c_2)$.
Linearising these ratios around the conditional mode (found by four Gauss--Newton iterations starting
from $\hat{\vc}$, as implemented in \texttt{pizzetti}) turns the prior into a Gaussian quadratic form in
$\vc$ that combines analytically with $\mF$ and $\hat{\vc}$. Compared against direct numerical
integration, this linearisation is accurate to $\lesssim2\times10^{-3}$ nats in log-likelihood
differences for realistic priors, and to $\approx0.01$ nats even in an extreme prior-dominated regime.
\end{enumerate}

\section{Integration along the impact parameter}
\label{sec:bprofile}

After the analytic marginalisation, the posterior $p(\vth\,|\,\vy)\propto\pi(\vth)\int_{\mathcal{C}}\mathcal{L}\,d^3c$ depends only on the transit geometry.
This section describes the second step of Sect.~\ref{sec:steps}, a reparametrisation that removes the curvature of the remaining degeneracy and a one-dimensional profile of the impact parameter, along which the other parameters are integrated by Laplace approximations.

\begin{figure*}
\centering
\includegraphics[width=\textwidth]{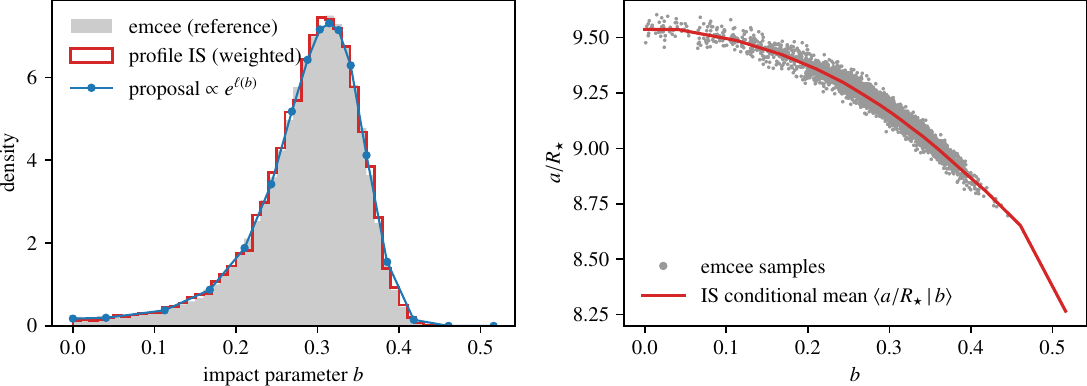}
\caption{Profile importance sampling on the simulated light curve of Sect.~\ref{sec:sim}
($b_{\rm true}=0.35$). Left: marginal posterior of the impact parameter $b$ from long reference
\texttt{emcee} chains (grey filled histogram), the Laplace profile proposal $\propto e^{\ell(b)}$
evaluated at the nodes of its adaptive grid (blue curve and points, terminating at the boundary wall
$b=0$), and the importance-weighted posterior from profile importance sampling (red step histogram).
Right: the curved $b$--$a/\Rs$ degeneracy traced by the reference \texttt{emcee} samples (grey points)
and the importance-weighted conditional mean $\langle a/\Rs\,|\,b\rangle$ recovered by profile importance
sampling (solid red curve).}
\label{fig:profile}
\end{figure*}

\subsection{Geometry of the marginal posterior}

Analytic marginalisation simplifies the posterior geometry in three ways that directly accelerate
numerical sampling. First, it reduces the dimensionality of the parameter space by removing the
limb-darkening coefficients and the flux baseline. Second, it eliminates the hard boundaries of the unit
square $q_{1,2}\in[0,1]$ and the non-linear square-root map, because the physical cone enters smoothly
through the orthant probability $P(\vth)$. Third, it removes the strong degeneracy between the overall
flux scale and the limb-darkening profile. Together, these simplifications substantially shorten the
autocorrelation times of ensemble MCMC samplers even without changing the sampling algorithm,
particularly in multi-band fits where the marginal dimension remains fixed regardless of the number of
passbands.

Within the remaining geometric subspace, a single curved degeneracy persists, coupling the impact
parameter $b$ and the scaled semi-major axis $a/\Rs$ (Fig.~\ref{fig:profile}, right). Physically, this
ridge reflects the observables that a transit light curve directly constrains, namely the total transit duration
$T_{14}$, the ingress/egress duration, and the transit depth \citep{Seager2003,Carter2008}. For circular
orbits, we therefore sample $T_{14}$ in place of $a/\Rs$ via
\begin{equation}
\left(\frac{a}{\Rs}\right)^2 = b^2 + \frac{(1+p)^2-b^2}{\sin^2(\pi T_{14}/P)},
\end{equation}
including the Jacobian $|\partial(a/\Rs)/\partial T_{14}|$ to preserve a uniform prior in $a/\Rs$ (when
orbital eccentricity is non-zero and held fixed at its catalogue value, we sample $a/\Rs$ directly using
the exact eccentric sky-projected separation $z(t)$).

\subsection{Profile of the impact parameter}
\label{sec:bgrid}

Along the single remaining non-Gaussian coordinate $b$, the marginal posterior is still skewed, truncated
by the physical boundary at $b=0$ (since the light curve depends only on $b^2$), and non-linearly coupled
to $a/\Rs$. These features slow down MCMC mixing and defeat standard single-mode Laplace approximations.
In our experiments, a single-mode Gaussian or Student-$t$ proposal centred at the global maximum
frequently missed the low-$b$ tail while yielding an apparently healthy Pareto tail diagnostic $\hat k$
\citep{Vehtari2024}, because sample-based weight diagnostics cannot detect probability mass in regions
that the proposal never visits.

To capture the full support of the posterior in $b$, we integrate over the other parameters along a
one-dimensional profile of $b$, taking advantage of the nearly Gaussian conditional distribution of the
remaining four geometric parameters $\vth'$. Starting from the global maximum of the marginal
log-posterior, we step outward in $b$ in both directions on an adaptive grid until the profile log-density
has fallen by 12 nats below its peak or reached the boundary wall $b=0$. At each grid point, we maximise
the log-posterior over $\vth'$ and evaluate their conditional Hessian, obtaining the conditional mode
$\boldsymbol{\mu}(b)$, the conditional covariance $\mathsf{S}(b)$, and the Laplace approximation to the
marginal log-density \citep{TierneyKadane1986},
\begin{equation}
\ell(b) = \max_{\vth'}\ln p(b,\vth'\,|\,\vy) + \tfrac12\ln|\mathsf{S}(b)| .
\label{eq:lb}
\end{equation}
The profile thus gives an approximate marginal density $\propto e^{\ell(b)}$ of $b$ and, through $\boldsymbol{\mu}(b)$ and $\mathsf{S}(b)$, a Gaussian approximation to the conditional distribution of $\vth'$ at each $b$.
It thus marginalises over $\vth'$ via Laplace approximations, whose residual errors are corrected exactly by the importance weights of Sect.~\ref{sec:sampler}.
As shown in Fig.~\ref{fig:profile}, the profile captures both the curved conditional ridge in
the $(b,a/\Rs)$ plane (right) and the skewed, boundary-truncated marginal distribution of $b$ (left).

\section{Importance sampling of the marginal posterior}
\label{sec:sampler}

\subsection{Importance sampling with the profile proposal}
\label{sec:profile}

The analytic marginalisation and the profile of $b$ also make it possible to replace Markov chains
altogether with \emph{importance sampling} \citep[e.g.][]{Hesterberg1995,Vehtari2024}. Whereas an MCMC
sampler explores the posterior by taking hundreds of thousands of sequential, correlated random-walk steps,
importance sampling draws parameter vectors $\vth_i$ directly and independently from a tractable proposal
distribution $g(\vth)$ chosen to approximate the target posterior $p(\vth\,|\,\vy)$, and corrects for any
residual mismatch by weighting each draw by the exact density ratio $\varpi_i = p(\vth_i\,|\,\vy)/g(\vth_i)$.
Every draw is statistically independent, so there is no burn-in phase, no chain autocorrelation, and
no walker tuning. Once the proposal is constructed, a few thousand independent evaluations suffice to map
the full posterior, cutting the number of likelihood evaluations by one to two orders of magnitude.

Importance sampling only succeeds when the proposal $g(\vth)$ closely matches the shape
and support of the target posterior. In higher dimensions or along strongly non-Gaussian ridges, even a
modest mismatch causes a handful of draws to dominate the weights and collapses the effective sample size.
On a conventional transit posterior, local Gaussian or Student-$t$ proposals must approximate the curved
$b$--$a/\Rs$ ridge alongside the skewed, hard-bounded limb-darkening and baseline directions $(q_1,q_2,f_0)$
all at once, leading to heavy weight tails and clipped support. We confirmed this on the light curves of
Sect.~\ref{sec:kepler}, where applying the same sampler to the conventional posterior is frequently inaccurate
because the proposal misses probability mass pressed against the unit-square boundaries, without its own
diagnostics always flagging the omission. By contrast, analytic marginalisation removes the
truncated-cone directions and the $T_{14}$ reparametrisation straightens the geometric ridge, leaving a
five-dimensional posterior that is nearly Gaussian in every parameter except $b$. On this marginal posterior,
importance sampling is reliable without tuning, requires several times fewer evaluations than on the
conventional target, and unlocks its large speed-up over MCMC.

We draw $b$ from the one-dimensional piecewise-linear density $\propto e^{\ell(b)}$ on the grid of Sect.~\ref{sec:bgrid}, draw
the remaining parameters $\vth'$ conditionally from a broadened multivariate Student-$t$
distribution whose mean and covariance are interpolated in $b$, and weight each draw by the exact ratio
$p(b,\vth'\,|\,\vy)/g(b,\vth')$. We regularise the weights using Pareto-smoothed importance sampling
\citep{Vehtari2024} and verify convergence via the tail-index diagnostic $\hat k$, requiring $\hat k<0.5$
so that the importance weights have finite variance. All draws are randomised quasi-Monte Carlo points, that is scrambled Sobol
sequences mapped through the inverse distribution functions of the proposal \citep{Owen2013}. They cover the proposal more evenly than
independent draws and lower the Monte Carlo variance of the posterior quantiles about fivefold at equal cost \citep{He2022}. The sampler
adds draws until the Monte Carlo error of the quantiles, measured from eight independently scrambled replicates, is below $0.03\sigma$ and
the effective sample size reaches 4000, about twice the recommended minimum \citep{Agarwal2021}, so that
corner plots of the resampled draws are smooth. Whenever $\hat k\ge0.5$, the sampler automatically
refines the grid and applies a defensive mixture \citep{Hesterberg1995}, then splits the posterior at the grazing boundary (Sect.~\ref{sec:strata}), and finally
refines all draws adaptively \citep{Cornuet2012}, until the diagnostics are satisfied. Full algorithmic details are given in Appendix~\ref{app:sampler}.
Finally, for each weighted geometric draw, a limb-darkening vector $\vc$ is drawn conditionally from the
Bernstein cone as described in Sect.~\ref{sec:recover}.

The conditional optimisations along the grid in $b$ require a median of about 2400 evaluations of Eq.~(\ref{eq:marg})
in total, and the quasi-random importance draws a further 5700. Most of the computational cost therefore lies in the draws.

\subsection{Stratified importance sampling at the grazing boundary}
\label{sec:strata}

One profile of $b$ suffices for most light curves, but it can fail where the posterior reaches the grazing
boundary $b=1-p$, that is, $\gamma\equiv(1-b)/p=1$ \citep{Gilbert2022}. For $\gamma>1$ the whole planet crosses the stellar
disk, and the transit depth fixes $p$. For $\gamma<1$ the planet covers only the limb, and a larger planet on a
more oblique chord produces almost the same shallow dip, so that the posterior extends along a long ridge towards large
$p$. The posterior thus changes shape at this boundary, and a proposal built from one profile in one set of
coordinates cannot follow both shapes.

Where this happens, we split the posterior at $\gamma=1$ and integrate each side separately, with no overlap and no MCMC.
This is stratified sampling, the partition of an integration domain into non-overlapping strata that are
sampled separately, of which \citet{Neyman1934} gave the classic treatment. Combined with importance sampling, it is known as stratified
importance sampling \citep[e.g.][]{Owen2013}. Each side receives its own profile proposal, constructed as in
Sect.~\ref{sec:profile} but in coordinates suited to that side, and its own importance weights
(Appendix~\ref{app:sampler}). The mean of the unnormalised weights on one side estimates the integral of the posterior density over
that side, and the sum of the two integrals gives the total. This setting differs from standard stratified
sampling in two respects. In the textbook case, the stratum probabilities are known in advance and
stratification serves only to reduce variance. Here, the stratum probabilities are themselves outputs of the
calculation, returning the posterior probability of a grazing orbit, while stratification provides a tailored
proposal on each side of the boundary.

The same change of shape motivates the umbrella sampling of \citet{Gilbert2022}, which runs MCMC in separate
windows of $\gamma$. A Markov chain moves in small steps, so the grazing and non-grazing windows must be connected by a
transition window through which chains can cross the boundary. Importance-sampling draws are independent
and never have to cross it, so no transition window is needed, and the two stratum integrals simply sum.

The split runs only where it is needed, so it adds no cost to other fits. When the first profile passes its diagnostics, no split
is made, and stratified importance sampling reduces to the single-profile sampler of Sect.~\ref{sec:profile}.

\section{Speed and accuracy compared with MCMC}
\label{sec:tests}

We validate the analytic marginalisation and importance sampler using the quadratic
limb-darkening law under the physical prior of \citet{Kipping2013}. On each light curve, we compare
three inference strategies that sample the exact same target posterior, namely (A) a conventional Markov chain
Monte Carlo (MCMC) fit that samples the transit geometry $\vth$, the limb-darkening parameters
$(q_1,q_2)$, and the baseline flux $f_0$ with \texttt{emcee}, (B) \texttt{emcee} applied to the marginal
posterior over $\vth$ alone (Eq.~\ref{eq:marg}), and (C) profile importance sampling on the marginal
posterior, stratified at the grazing boundary where needed (Sects.~\ref{sec:profile} and~\ref{sec:strata}). In strategies (B) and (C), the limb-darkening coefficients and
baseline flux are recovered conditionally from the Bernstein cone (Sect.~\ref{sec:recover}).

To compare sampling efficiency independently of hardware and implementation language, we measure
computational cost primarily in likelihood evaluations, and convert these counts into single-core
wall-clock runtimes in Sect.~\ref{sec:runtime}. All reference \texttt{emcee} chains are run until the
chain length exceeds 50 integrated autocorrelation times ($\tau$) for every parameter and the estimate of
$\tau$ has stabilised to within 1\%. We quantify posterior accuracy by the maximum difference across the
2.5, 16, 50, 84, and 97.5\% quantiles over all parameters, expressed in units of the reference posterior
standard deviation ($|\Delta q|/\sigma$).

On the 100 benchmark light curves of Sect.~\ref{sec:kepler}, we also run two widely used transit-fitting packages with their recommended settings.
The first is the No-U-Turn sampler \citep[NUTS,][]{Hoffman2014}, a variant of Hamiltonian Monte Carlo, in \texttt{PyMC} \citep{AbrilPla2023} with the light-curve model of \texttt{exoplanet} \citep{ForemanMackey2021}.
Following the \texttt{exoplanet} tutorials, it starts from the maximum a posteriori point and draws two chains of 1000 tuning and 1000 posterior steps with a dense mass matrix and a target acceptance rate of 0.95.
For circular orbits it samples the logarithm of the transit duration in place of $a/\Rs$, with the Jacobian that keeps the prior uniform in $a/\Rs$.
The second is \texttt{juliet} \citep{Espinoza2019}, which combines \texttt{batman} with nested sampling in \texttt{dynesty} \citep{Speagle2020}, here with its default of 500 live points.
Both use the priors and the forward model of strategy (A), including the sub-exposures, and run on one core per light curve.

\subsection{Synthetic injection-recovery test}
\label{sec:sim}

\begin{figure*}
\centering
\includegraphics[width=\textwidth]{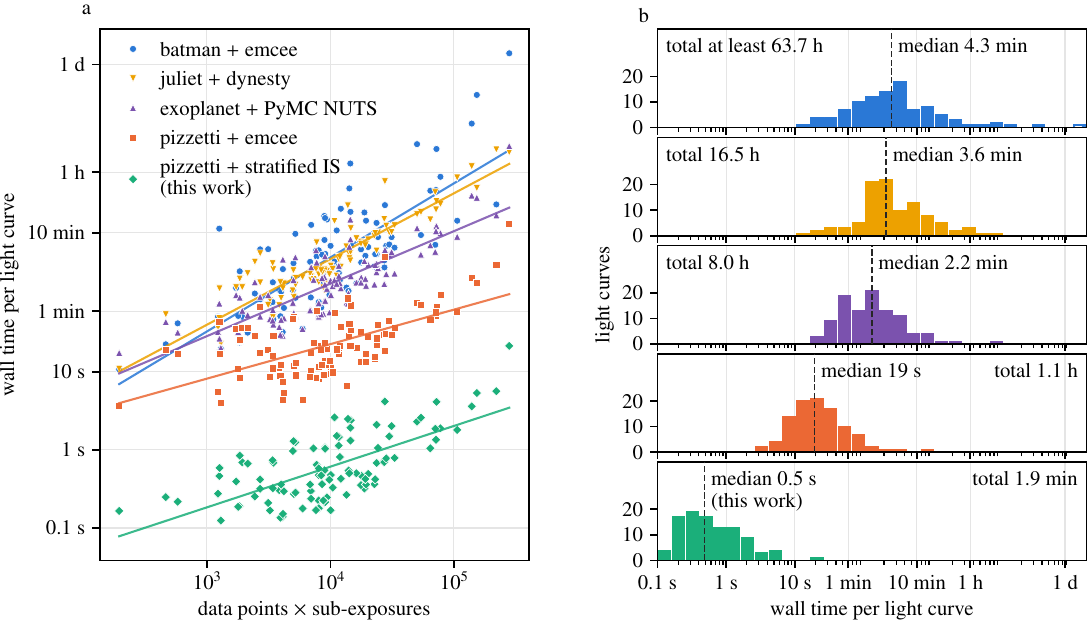}
\caption{Single-core wall-clock runtime across the 100 benchmark light curves on an AMD Ryzen~9 7950X.
(a) Runtime per light curve as a function of the number of model evaluation points (photometric data
points times sub-exposures) for the conventional fit with \texttt{batman} and \texttt{emcee} (blue
circles), \texttt{juliet} with \texttt{dynesty} (yellow triangles), NUTS in \texttt{exoplanet} and \texttt{PyMC} (purple triangles), \texttt{emcee} on the marginal posterior (orange squares), and stratified importance sampling
(green diamonds), with power-law fits (solid lines). (b) Histograms of the same runtimes, sorted by median runtime, showing
medians (vertical dashed lines) and cumulative totals across all 100 light curves. The hatched bar marks the
conventional fit of Kepler-78\,b, which reached the wall-time cap of 10\,h before converging (a lower bound).}
\label{fig:runtime}
\end{figure*}

\begin{figure}
\centering
\includegraphics{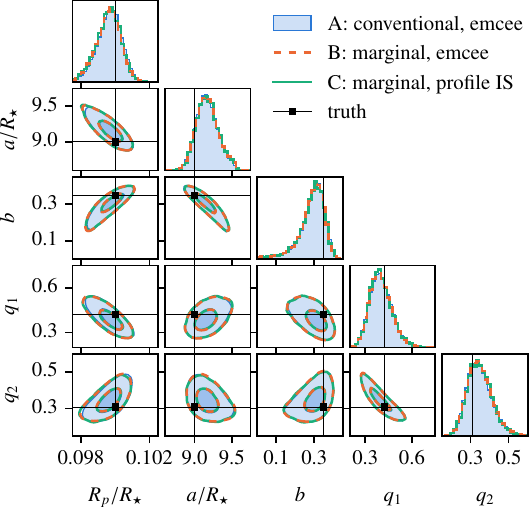}
\caption{Marginal and joint posteriors (showing 1$\sigma$ and 2$\sigma$ contours) for the simulated
hot-Jupiter light curve ($b_{\rm true}=0.35$): conventional fit with \texttt{emcee} (A, blue filled
contours), \texttt{emcee} on the marginal posterior (B, orange dashed), and profile importance sampling
on the marginal posterior (C, green solid). Thin black lines and squares mark the injected truth values
($p=R_p/\Rs=0.10$, $a/\Rs=9.0$, $b=0.35$, $q_1=0.4225$, $q_2=0.3077$). Limb-darkening parameters
$(q_1,q_2)$ in B and C are recovered conditionally from the Bernstein cone (Sect.~\ref{sec:recover}), and C is plotted using its importance weights.}
\label{fig:corner}
\end{figure}

We first test ground-truth recovery on the simulated benchmark light curve from the \texttt{pizzetti} drop-in example, a hot Jupiter ($p=0.10$, $a/\Rs=9.0$, $P=3.5$\,d, $(u_1,u_2)=(0.40,0.25)$) observed across seven
transits at a 2\,min cadence with 500\,ppm Gaussian white noise. Figure~\ref{fig:corner} compares the
posteriors from strategies (A), (B), and (C) for an injected impact parameter $b_{\rm true}=0.35$. All
three methods recover the injected truth and produce visually indistinguishable one- and two-dimensional
posterior contours across both the transit geometry ($p$, $a/\Rs$, $b$) and the conditionally drawn
limb-darkening parameters $(q_1,q_2)$, agreeing in every quantile to within $0.11\sigma$. Repeating the
experiment at $b_{\rm true}=0.00$ and $0.70$ yields the same agreement ($|\Delta q|/\sigma\le0.12$),
including accurate recovery of the boundary-truncated low-$b$ tail ($b<0.15$) that single-mode Laplace
proposals miss.

While the three strategies recover identical posteriors, their computational costs differ by more than an
order of magnitude. Reaching convergence at $b_{\rm true}=0.35$ required 752\,000 evaluations for the
conventional MCMC fit and 336\,000 for MCMC on the marginal posterior, compared with 17\,800 for profile importance sampling, a 42-fold reduction relative to the conventional fit. Controlled tests on this
synthetic system also isolate the individual contributions to MCMC mixing described in
Sect.~\ref{sec:sampler}. Reparametrising $a/\Rs$ by the duration $T_{14}$ halves the integrated
autocorrelation time of \texttt{emcee}, while analytic marginalisation in simulated multi-band fits
reduces the autocorrelation time of the slowest-mixing parameter from 254 to 66 steps for one band, from
533 to 73 for four bands, and from 743 to 56 for eight bands (where the conventional fit must explore 28
dimensions whereas the marginal posterior retains only 4).

\subsection{Benchmark on 100 Kepler, K2, TESS, and CHEOPS light curves}
\label{sec:kepler}

\begin{table*}
\caption{Benchmark across 100 Kepler, K2, TESS, and CHEOPS light curves: median likelihood evaluations to
a converged posterior and worst-case quantile discrepancy.}
\label{tab:tests}
\centering
\begin{tabular}{lrrrrrrcc}
\hline\hline
Group & $N_{\rm LC}$ & points\tablefootmark{a} & conv. & marg.+emcee & IS & ratio\tablefootmark{b} &
IS $|\Delta q|/\sigma$\tablefootmark{c} & conv. $|\Delta q|/\sigma$\tablefootmark{d} \\
\hline
Kepler, short cadence & 8 & 25\,491 & 764\,k & 360\,k & 6.8\,k & 112 & 0.29 & 0.69 \\
Kepler, long cadence & 21 & 602 & 2.30\,M & 520\,k & 11.2\,k & 137 & 0.26 & 0.48 \\
K2, short cadence & 3 & 8\,026 & 1.64\,M & 296\,k & 10.0\,k & 95 & 0.27 & 0.52 \\
K2, long cadence & 13 & 227 & 1.98\,M & 416\,k & 13.8\,k & 168 & 0.39 & 8.48 \\
TESS, short cadence & 46 & 5\,237 & 804\,k & 304\,k & 7.6\,k & 105 & 0.27 & 16.59 \\
TESS, long cadence & 7 & 701 & 1.10\,M & 344\,k & 10.1\,k & 89 & 0.16 & 0.61 \\
CHEOPS, short cadence & 2 & 6\,654 & 3.36\,M & 524\,k & 7.1\,k & 467 & 0.09 & 0.12 \\
\hline
all & 100 & 2\,971 & 1.17\,M & 344\,k & 8.2\,k & 119 & 0.39 & 16.59 \\
 
\hline
\end{tabular}
\tablefoot{Columns 4--6: conventional fit with \texttt{emcee}, \texttt{emcee} on the marginal
posterior, and stratified importance sampling.
\tablefoottext{a}{Median number of photometric data points.}
\tablefoottext{b}{Median ratio of likelihood evaluations for the conventional fit to those for stratified
importance sampling.}
\tablefoottext{c}{Maximum quantile difference between stratified importance sampling and the reference MCMC
posterior across all parameters and all light curves in the group, in units of the posterior standard
deviation.}
\tablefoottext{d}{As column c, for the conventional fit, which does not use Eq.~(\ref{eq:marg}), taking the worse of its two seeds.}}
\end{table*}

To test the method across the full diversity of real space-based transit photometry, we applied all three
strategies to 100 light curves from Kepler \citep{Borucki2010}, K2, TESS, and CHEOPS. The sample was
selected to span cadences from 20\,s to 30\,min, impact parameters from $b=0$ to grazing, radius ratios
from $p=0.008$ to $0.28$, host stars from M dwarfs to A stars and giants, eccentric orbits, young and
spotted hosts, and transit signal-to-noise ratios from 9 to 3500. Light curves were retrieved with
\texttt{lightkurve} \citep{Lightkurve2018} and detrended using a biweight filter \citep{Hippke2019wotan}
with the transits masked and a window of $2.2\,T_{14}$, widened where needed to span the masked transit and five cadences on each side. For K2, the cadences from 0.5\,h before to 1\,h after each flagged thruster firing were removed first. All three strategies fit the exact same detrended time series, so this
benchmark isolates posterior sampling performance from detrending choices (Sect.~\ref{sec:discussion}). Long-cadence exposures were integrated by averaging the model over
sub-exposures placed at the midpoints of equal sub-intervals, rather than the edge-inclusive grid of \texttt{batman} (version 2.5.1), which introduces excess temporal smearing at long cadence. Target-specific pre-processing, the sub-exposure quadrature comparison, and per-target results are
detailed in Appendix~\ref{app:tests} (Figs.~\ref{fig:tests} and~\ref{fig:tests2}).

Table~\ref{tab:tests} summarises the benchmark results by mission and cadence. Across all 100 light
curves (300 independent importance-sampling runs), stratified importance sampling passed its convergence
diagnostics in every run and reproduced the converged MCMC reference quantiles to within
$|\Delta q|/\sigma\le0.39$, with a median discrepancy of $0.09\sigma$. Independent importance-sampling
runs initialised with different random seeds differ from one another by about the same amount (median
$0.10\sigma$), demonstrating that the small residual differences reflect the Monte Carlo noise of a
finite draw size rather than any systematic bias. In fact, on several targets with extended grazing or
low-$b$ tails (Appendix~\ref{app:tests}), importance sampling
captured tail probability mass that standard-initialised \texttt{emcee} chains explored only after
hundreds of thousands of steps or missed entirely.

One profile sufficed in 232 of the 300 runs. Another 43 runs, on 21 light curves, split the posterior at the grazing boundary
(Sect.~\ref{sec:strata}), and the remaining 25 used the other steps of Appendix~\ref{app:sampler}.

The reference chains rely on Eq.~(\ref{eq:marg}) themselves, so this agreement does not test that equation.
We therefore test it on the same light curves in two ways that avoid it. First, at 43 geometries drawn from
each posterior, including the extremes of $p$ and $b$, we integrated the conventional likelihood $\mathcal{L}(\vy\,|\,\vth,q_1,q_2,f_0)$ directly,
with Gauss--Legendre nodes in $(q_1,q_2)$ and the Gaussian integral over $f_0$. Dividing the integrand by
$w(\vc)$ gives the left-hand side of Eq.~(\ref{eq:marg}) without any sampling. The ratio to Eq.~(\ref{eq:marg}) must equal the
known constant $2(2\pi)^{3/2}$ at every geometry. Across all 100 light curves of the earlier 2\,d detrending, the logarithm of this ratio agrees with the constant to within $2\times10^{-5}$ nats at the median geometry and varies by at most $2.3\times10^{-4}$ nats across the geometries of any single light curve, even where $p$ approaches its prior bound of 0.5 in the grazing tail of K2-100\,b. Second, the conventional fits do not use Eq.~(\ref{eq:marg}) at all (last column of Table~\ref{tab:tests}, circles in Figs.~\ref{fig:tests} and~\ref{fig:tests2}). The worse of their two seeds differs from the reference by a median of $0.17\sigma$, compared with $0.11\sigma$ between independent reference chains. Twelve light curves exceed $0.5\sigma$ and four exceed $1\sigma$, in every case owing to a poorly sampled tail. Both conventional runs on LHS~1140\,b (120\,s) miss the grazing tail recovered by the marginal samplers, placing the 97.5\% quantile of $p$ at $0.10$ rather than $0.27$, while in both runs on WASP-55\,b and one run each on HAT-P-2\,b and WASP-85\,A\,b, walkers lingered on the flat low-$b$ end of the $(a/\Rs,b)$ ridge and introduced a spurious low-$b$ tail (whereas the second runs on HAT-P-2\,b and WASP-85\,A\,b agree to within $0.08\sigma$ and $0.52\sigma$).

In computational cost, stratified importance sampling required a median of $8200$ likelihood evaluations
per light curve, compared with $344\,000$ for \texttt{emcee} on the marginal posterior and
$1.17\times10^6$ for the conventional MCMC fit (Table~\ref{tab:tests}). Analytic marginalisation alone
accelerates \texttt{emcee} by a median factor of $3.1$ in likelihood evaluations, and replacing MCMC on
the marginal posterior with stratified importance sampling yields a further 38-fold reduction. Combined, this reduces the number of likelihood evaluations by a median factor of 119 relative to a conventional MCMC fit (ranging from
89$\times$ on TESS long cadence to 467$\times$ on CHEOPS). Thus, the order-of-magnitude reduction in
likelihood evaluations stems primarily from replacing MCMC with importance sampling rather than from
dimensionality reduction alone. Marginalising the limb darkening provides a more modest direct
speed-up for MCMC, and it carries a slightly higher per-evaluation cost (Sect.~\ref{sec:runtime}), but it is
the step that makes importance sampling reliable (Sect.~\ref{sec:profile}) and keeps the sampled dimension constant in multi-band fits
(Sect.~\ref{sec:sim}).

These factors refer to \texttt{emcee}, whose stretch move proposes each step along the line through another
walker. This move handles linear correlations well, but it mixes slowly along curved ridges and in higher dimensions, so
part of the factor of 119 reflects the choice of sampler, and a sampler better suited to this geometry may
require fewer evaluations for strategies (A) and (B), as we test with Hamiltonian Monte Carlo and nested sampling in Sect.~\ref{sec:runtime}. The factors count likelihood evaluations and therefore exclude the bookkeeping of \texttt{emcee} itself.

\subsection{Single-core wall-clock runtime}
\label{sec:runtime}

\begin{figure*}
\centering
\includegraphics[width=\textwidth]{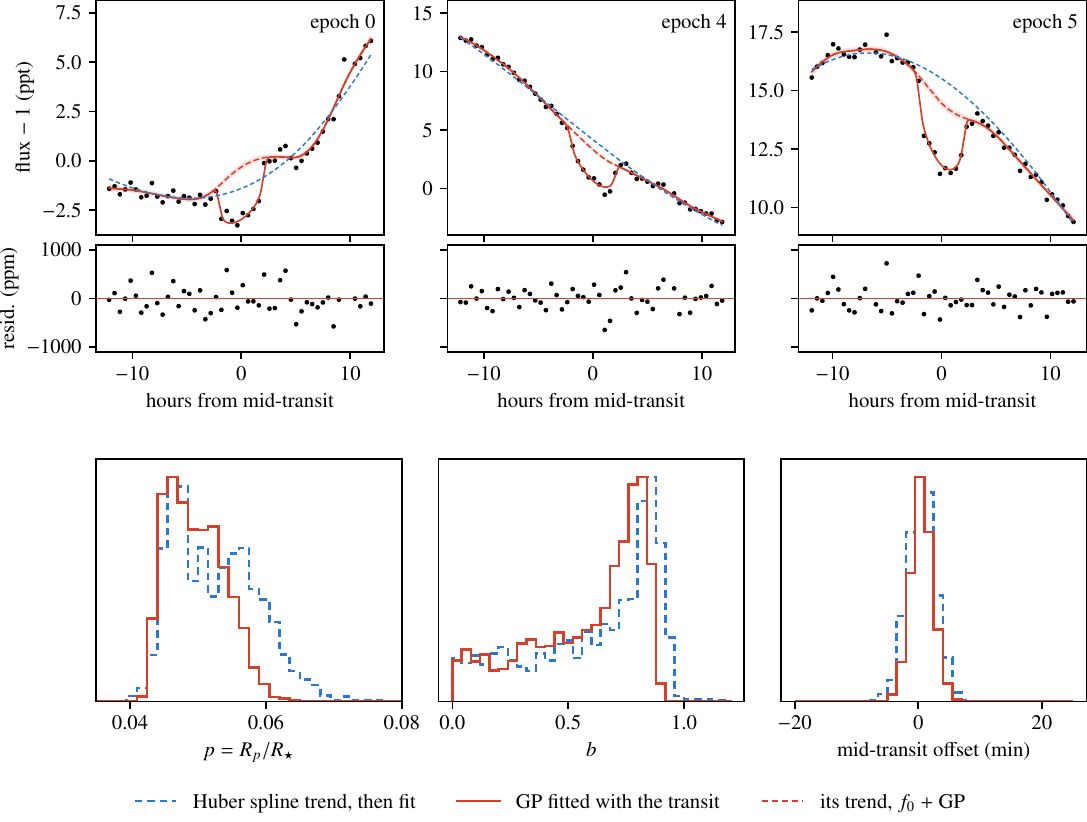}
\caption{Joint transit and Gaussian-process (GP) fit to the undetrended EVEREST K2 light curve of the
young planet K2-33\,b. Top: three of the ten transit windows spanning $\pm3\,T_{14}$ around mid-transit, each
shown on its native relative flux scale. Black points show the unbinned photometry, the solid red curve shows
the posterior mean of the joint transit-plus-GP model, and the dashed red curve with shaded band shows the
inferred stellar baseline ($f_0$ plus GP) and its $1\sigma$ uncertainty ($\approx160$\,ppm). For comparison,
the dashed blue curve shows an empirical trend fitted across the masked transits using a robust Huber spline.
The lower sub-panels display the residuals of the joint GP fit (rms of 270\,ppm). Bottom: marginal posterior
distributions (scaled to unit peak height) for the radius ratio $p=R_p/\Rs$, impact parameter $b$, and
mid-transit time offset relative to the linear ephemeris, comparing the joint GP fit (solid red) against a
conventional transit fit to the spline-detrended light curve (dashed blue).}
\label{fig:gp}
\end{figure*}

Figure~\ref{fig:runtime} converts the evaluation counts across the 100 benchmark light curves into
wall-clock runtimes on a single core of an AMD Ryzen~9 7950X. Depending on the number of model evaluation
points, a single evaluation of the marginal
likelihood (Eq.~\ref{eq:marg}) takes $13\,\mu\text{s}$ to $0.85\,\text{ms}$ in the batches of parameter vectors that the samplers evaluate, compared with
$10\,\mu\text{s}$ to $4.7\,\text{ms}$ for a single forward light curve in \texttt{batman}. Over the 100
light curves, evaluating the marginal likelihood costs a median of 1.3 times as much as computing one
light curve in \texttt{pizzetti} \citep{pizzetti}, and only 0.23 times as much as computing one in
\texttt{batman}.

Combining these per-evaluation costs with the evaluation counts yields a median single-core runtime of
0.5\,s per light curve for stratified importance sampling, compared with 19\,s for \texttt{emcee} on the
marginal posterior and 4.3\,min for the conventional fit with \texttt{batman} (Fig.~\ref{fig:runtime}b).
Across the 100 light curves, stratified importance sampling takes 1.9\,min in total, versus 1.1\,h for
marginal MCMC and at least 64\,h for conventional MCMC with \texttt{batman} (at least 10\,h when using \texttt{pizzetti}'s
forward model in the conventional fit), as both conventional runs on Kepler-78\,b reached the wall-time cap of 10\,h before converging. No light curve needs more than one minute under importance sampling. The longest, Kepler-78\,b (22\,s),
has 18\,700 long-cadence points ($280\,000$ sub-exposures) and a free orbital period.
Across the benchmark range, the conventional runtime scales approximately as $n^{0.9}$ with the number $n$ of model evaluation points (data points times sub-exposures), reaching roughly an hour at $n=10^5$. Stratified importance sampling scales approximately as $n^{0.5}$ over the same range, requiring only a few seconds at $n=10^5$ and 22\,s for Kepler-78\,b ($n=2.8\times10^5$, compared with at least 33\,h when evaluating the capped conventional runs with \texttt{batman}).

The two established packages lie between the conventional and the marginal \texttt{emcee} fits (Fig.~\ref{fig:runtime}).
NUTS in \texttt{exoplanet} needs a median of 2.2\,min per light curve and 8.0\,h in total, with a median of 177\,000 gradient evaluations, and \texttt{juliet} needs 3.6\,min and 16.5\,h, with a median of 454\,000 likelihood evaluations.
Per light curve, this is a median of 205 and 469 times the runtime of stratified importance sampling.
With the recommended settings, their posteriors are also less accurate.
In a single run per light curve, the largest quantile difference from the reference exceeds $1\sigma$ on 9 light curves with NUTS and on 15 with \texttt{juliet}, whereas stratified importance sampling stays below $0.39\sigma$ in all three runs on every light curve.
NUTS reports divergent transitions on 43 light curves and a split-$\hat R$ above 1.01 on 41, so two chains of 1000 draws are often too short for these posteriors.
\texttt{juliet} recovers the medians but misplaces the outer quantiles, most strongly at high impact parameters, as for TrES-3\,b, WASP-19\,b, and WASP-34\,b.

\subsection{Joint Gaussian-process modelling of stellar variability}
\label{sec:gp}

In the benchmark of Sect.~\ref{sec:kepler}, stellar variability is removed prior to fitting by applying a
biweight filter with the transits masked, and the subsequent transit fit treats the detrended flux as exact.
Fitting an additive Gaussian process (GP) jointly with the transit model (Fig.~\ref{fig:gp}) eliminates this two-step approximation
while preserving the analytic marginalisation over the Bernstein cone. Specifically, for a total covariance
matrix $\Sigma=\mathsf{K}(A,\tau)+s^2\,\mathrm{diag}(\sigma_i^2)$, where $\mathsf{K}(A,\tau)$ is the GP
covariance kernel with amplitude $A$ and correlation timescale $\tau$, $\sigma_i$ are the quoted photometric
uncertainties, and $s$ is a white-noise jitter scaling factor, let $\Sigma=\mathsf{L}\mathsf{L}^{\mathsf T}$
denote its Cholesky factorisation. The marginal likelihood of Eq.~(\ref{eq:marg}) then applies directly to the
whitened design matrix $\mathsf{L}^{-1}\mA$ and whitened flux vector $\mathsf{L}^{-1}\vy$, with the Fisher
matrix $\mF=\mA^{\mathsf T}\Sigma^{-1}\mA$ entering the orthant probability $P(\vth)$ and the log-determinant
penalty $-\tfrac12\ln|\Sigma|=-\sum_i\ln L_{ii}$ retained in the log-likelihood because $\Sigma$ depends on
$(A,\tau,s)$. Consequently, both the limb-darkening coefficients $\vc$ and the baseline flux $f_0$ are still
marginalised analytically, while the three hyperparameters $(A,\tau,s)$ are sampled alongside the transit
geometry $\vth$ under log-uniform priors.

We model the correlated stellar signal with the kernel of a stochastically driven, critically damped
harmonic oscillator of quality factor $1/\sqrt2$ \citep{ForemanMackey2017},
$k(\Delta t)=A^2e^{-x}(\cos x+\sin x)$ with $x=|\Delta t|/(\sqrt2\,\tau)$, which produces smooth, aperiodic
variations. This kernel corresponds to a two-state linear stochastic differential equation, so the
whitened vectors $\mathsf{L}^{-1}\vy$ and $\mathsf{L}^{-1}\mA$ are obtained directly as the normalised
innovations of the associated Kalman filter. This state-space formulation scales linearly with the number of
data points for arbitrary time sampling and matches a dense Cholesky factorisation to within $10^{-10}$ in
$\ln\mathcal{L}$. Any constant offset in the GP is degenerate with the unocculted baseline $f_0$, so only their
sum is constrained by the data. To preserve the local baseline trend across each individual transit, the light
curve is fitted in the time domain without phase-folding.

Figure~\ref{fig:gp} illustrates this joint model on the EVEREST K2 light curve \citep{Luger2016} of
K2-33\,b, a Neptune-sized planet orbiting a young, 5--10\,Myr pre-main-sequence star \citep{David2016}, cut
into ten undetrended windows of width $\pm3\,T_{14}$ around the individual transits. Whereas the transit depth
is $2.5$\,ppt, rotational modulation alters the stellar flux by up to $3$\,ppt over the course of a single
transit, and several transits coincide with local extrema of the stellar variability. Even in this strongly
modulated regime, profile importance sampling converges in $1.5\times10^4$ likelihood evaluations ($\hat
k=0.14$, requiring $2.5$\,s on a single core) and recovers a GP amplitude of $A\approx10$\,ppt and a
correlation timescale of $\tau\approx0.8$\,d ($\approx5\,T_{14}$).

This system highlights the limitations of pre-detrending in the presence of rapid stellar variability. A
2\,d biweight filter is too inflexible to track the stellar modulation,
misestimating the flux adjacent to the transits by up to $3.3$\,ppt and leaving point-to-point residuals of
$1.5$\,ppt ($p=0.0467^{+0.0136}_{-0.0040}$). The $2.2\,T_{14}$ window of the benchmark (Sect.~\ref{sec:kepler}) gives $p=0.0498^{+0.0067}_{-0.0037}$. Narrowing the filter window does not resolve this issue, because
masking the transit renders the local window one-sided near ingress and egress, causing the interpolated trend
to jump discontinuously across the mask boundaries on steep flux gradients. Removing the K2 thruster-firing
points and fitting a robust Huber spline with a knot spacing of $4\,T_{14}$ \citep{Hippke2019wotan} across the
masked transits bridges the transits smoothly and matches the out-of-transit flux to within $0.4$\,ppt
(Fig.~\ref{fig:gp}, dashed blue curves). Even so, the spline fit leaves residual scatter of $0.49$\,ppt per
point that the subsequent transit fit must absorb as inflated white noise, whereas the joint GP model reduces
the white-noise component to $0.30$\,ppt. Both the spline-detrended fit and the joint GP fit yield consistent
mid-transit times (uncertainties of $\pm2.1$ and $\pm1.8$\,min, differing by $0.02\sigma$) and radius ratios
($p=0.0520^{+0.0075}_{-0.0058}$ for the spline versus $p=0.0493^{+0.0050}_{-0.0041}$ for the GP), with the
joint GP yielding a noticeably tighter posterior in $p$. By contrast, fitting the same windows without
detrending or a GP shifts the mid-transit time by $52$\,min and produces a bimodal posterior in $p$.

To assess the broader robustness of the joint GP approach, we refitted 14 light curves from
Sect.~\ref{sec:kepler} directly on their undetrended photometry. All 14 runs satisfied the convergence
diagnostics of Sect.~\ref{sec:profile} (employing the bounded and adaptive refinement stages of
Appendix~\ref{app:sampler} whenever a GP hyperparameter was unconstrained by the data), and ten agreed with the
biweight-detrended fits to within $0.4\sigma$ across $p$, $a/\Rs$, and $b$. In injection-recovery tests with
synthetic trends on timescales comparable to $T_{14}$, the joint GP yielded conservative uncertainties on $p$
(with an rms standardised residual of $z=0.55$ across eight noise realisations), whereas pre-filtered fits were
systematically overconfident ($z=1.6$--$1.8$). On the young, active hosts AU~Mic and DS~Tuc~A, where the
variability amplitude exceeds the transit depth by a factor of six to eight and the correlation timescale
approaches the transit duration ($\tau\sim T_{14}$), the GP and pre-detrended estimates of $p$ differ by
$2.8\sigma$ and $2.3\sigma$, respectively. In this regime, a single-timescale GP kernel can partially absorb
the transit signal itself, making it unclear which estimate is more accurate.
This joint GP model is implemented in \texttt{pizzetti} for the quadratic
limb-darkening law and is not part of the benchmark of Sect.~\ref{sec:tests}.
Fitted jointly with the GP on the undetrended photometry of all 100 benchmark light curves, the same sampler needs a median of 3.8\,s per light curve on one core, seven times as long as after biweight detrending, and 22\,min in total instead of 1.9\,min (Appendix~\ref{app:gp_runtime}, Fig.~\ref{fig:gp_runtime}).

\section{Discussion}
\label{sec:discussion}

We emphasise first that analytic marginalisation over the Bernstein cone is not an approximation to a
conventional full-dimensional transit fit. Weighted by Eq.~(\ref{eq:weight}), the marginal posterior is
the same Bayesian posterior up to the quadrature error of $P(\vth)$ (below $10^{-4}$ nats), with the limb darkening and flux baseline integrated out
and recovered without loss of information via conditional draws (Sect.~\ref{sec:recover}). Although our
benchmarks in Sect.~\ref{sec:tests} focus on the quadratic law, the same marginalisation framework applies to
every law whose slope is monotonic in $\mu$ or $\sqrt\mu$ (Sect.~\ref{sec:laws}). The square-root law shares the exact quadratic cone, while the linear and fixed-exponent power-2 laws reduce to a bivariate
orthant probability. Only the four-parameter nonlinear law and its three-parameter special case have curved physical cones, and their
coefficients are also the most weakly constrained by transit photometry, which explains why they are
commonly fixed to stellar-atmosphere models or assigned box priors
\citep[e.g.][]{Parviainen2015,Espinoza2016}. For the four-parameter law, line integration of the probability of the curved region (Sect.~\ref{sec:nonlinear}) makes a physical prior practical, at about 10 to 80 times the runtime of the quadratic law.

The marginal likelihood (Eq.~\ref{eq:marg}) is smooth and deterministic and therefore independent of the numerical sampler. Beyond ensemble MCMC (\texttt{emcee}) and profile importance
sampling, it can be paired directly with nested sampling or Hamiltonian Monte Carlo (HMC), where removing
$(q_1,q_2)$ and the unit-square boundaries likewise simplifies the posterior geometry. Our approach is
also complementary to \citet{Ivashtenko2026}, who marginalise the squared radius ratio with a truncated
Gaussian while gridding the limb darkening, whereas we marginalise the limb darkening and baseline
exactly and sample the transit geometry. In our empirical benchmark, the light curves were
detrended once prior to fitting. Pre-detrending of this kind can slightly distort the transit profile and
does not propagate baseline uncertainties into the transit posterior, an effect not probed by our sampler
comparison. In principle, local linear detrending basis functions (such as polynomials, splines, or
instrumental cotrending vectors) can instead be marginalised analytically alongside $\vc$ via the Schur
complement (Sect.~\ref{sec:ext}), propagating baseline uncertainties without increasing the sampled
dimension. Implementing and validating this joint detrending is a natural next step, and the Gaussian-process
option of Sect.~\ref{sec:gp} is an implemented alternative.

Throughout this work, we have defined physical intensity profiles as everywhere positive and
monotonically darkening towards the limb, as appropriate for broadband optical and near-infrared
photometry. Narrowband, chromospheric, or ultraviolet observations, however, can exhibit limb
brightening. Limb-brightened profiles correspond to the mirror cone $c_0\ge c_1\ge c_2\ge0$ and can be
incorporated by evaluating a second orthant probability. The normalised limb-brightening domain is unbounded ($I(0)/I(1)>1$), however, so a flat prior in the coefficients would be improper and must be
paired with either an explicit upper bound or an informative prior.

The flat prior on the cone is improper as well, as $c_2$ is unbounded above. This is harmless for the
posterior, where the normalisation cancels, but it leaves the Bayesian evidence undefined. With a uniform prior of
width $\Delta f_0$ on the baseline and Kipping's normalised prior on $(q_1,q_2)$, the evidence is defined and equals
$(2/\Delta f_0)\int\pi(\vth)\int_{\mathcal{C}}\mathcal{L}\,w(\vc)\,d^3c\,d\vth$, where the numerical factor is the one verified in
Sect.~\ref{sec:kepler}. Models compared by Bayes factors must therefore share a stated baseline prior.
\texttt{pizzetti} computes this evidence directly without nested sampling. The mean of the unnormalised importance weights (Sect.~\ref{sec:profile}), summed over the strata where the posterior was split
(Sect.~\ref{sec:strata}), estimates the integral over $\vth$, and a conditional average of $w(\vc)$ over the Bernstein cone gives the prior weight.
The package returns $\ln Z$ with its Monte Carlo error for the uniform priors of Sect.~\ref{sec:tests}. It needs finite bounds on all free parameters, as the evidence depends on them.
On six simulated light curves, including grazing transits, the result lies within the quoted errors of single nested-sampling runs with \texttt{dynesty} \citep{Speagle2020}, of 0.05 to 0.18 nats, and within 0.16 nats of their means. Its Monte Carlo error is about 0.02 nats at $10^4$ to $10^5$ evaluations, compared with $7\times10^5$ to $3\times10^6$ for nested sampling, but like the importance weights themselves this error cannot detect a mode that no draw reached. A worked comparison is included in the package documentation.

Finally, two assumptions govern our framework. First, the marginal likelihood assumes Gaussian measurement errors. Correlated Gaussian noise with fixed hyperparameters modifies only $\Sigma$ in $\mF$
and $\hat{\vc}$, whereas free Gaussian-process hyperparameters must be sampled alongside $\vth$,
retaining the normalisation term $-\tfrac12\ln|\Sigma|$ in the log-likelihood. Section~\ref{sec:gp} shows
such a fit. Flares and other non-Gaussian features are not modelled and have to be removed first. Second,
profile importance sampling builds its one-dimensional grid along a single primary non-Gaussian parameter
($b$), treating the remaining parameters $\vth'$ as conditionally near-Gaussian. For simultaneous
multi-planet fits (which have one impact parameter per planet) or fits with free eccentricity
$(e,\omega)$, Eq.~(\ref{eq:marg}) still eliminates the limb-darkening and baseline dimensions in every
band, and the remaining geometry can be sampled with MCMC, nested sampling, or HMC. In single-planet
fits, any strong non-Gaussianity in $\vth'$ is detected by the Pareto diagnostic $\hat k$ and resolved by
the adaptive mixture refinement of Appendix~\ref{app:sampler}.

\section{Conclusions}
\label{sec:conclusions}

When expressed in the second-degree Bernstein polynomial basis, the physically allowed intensity profiles of
the quadratic limb-darkening law form a simple polyhedral cone, $0\le c_0\le c_1\le c_2$, in coordinates
where the transit light curve is an exact linear function of the coefficients. The linear, square-root,
logarithmic, and fixed-exponent power-2 laws share this polyhedral cone structure, whereas only the
four-parameter nonlinear law and its three-parameter special case have curved physical cones. Integrating the Gaussian likelihood over any
such polyhedral cone marginalises both the limb darkening and the out-of-transit flux baseline analytically,
as the product of a linear least-squares fit and a normal orthant probability, under a prior
equivalent to the uniform-triangle prior of \citet{Kipping2013}.

Together with reparametrising $a/\Rs$ by the transit duration $T_{14}$, this analytic marginalisation
reduces a standard seven- or eight-parameter transit fit to the five geometric parameters alone, leaving a
smooth posterior that is nearly Gaussian in every direction except the impact parameter $b$. Whereas importance
sampling on a conventional transit posterior needs tuning and can fail silently, this
simplified geometry makes it possible to replace Markov chains with an importance-sampling proposal built
along a one-dimensional profile of $b$, drawing independent posterior samples without burn-in or
autocorrelation. Where one profile does not suffice, stratifying the posterior at the grazing boundary integrates each side separately, with no overlap and no MCMC. Across simulated transits and 100 Kepler, K2, TESS, and CHEOPS light curves, stratified importance sampling
reproduces converged MCMC posteriors to within $0.39\sigma$ in a median single-core runtime of $0.5$\,s,
requiring a median of 119 times fewer likelihood evaluations than conventional MCMC and 38 times fewer
than MCMC on the marginal posterior. Marginalisation alone accelerates MCMC by a factor of 3.1. Most of the
reduction therefore comes from importance sampling, and marginalisation is what makes importance sampling reliable.
A direct integration of the conventional likelihood confirms Eq.~(\ref{eq:marg}) on all 100 light curves.
With sub-second single-core runtimes and constant dimensionality across passbands, this framework is well suited to large-scale transit surveys such as TESS and PLATO as well as multi-band transmission spectroscopy.

\section*{Code availability}
The marginal likelihood, conditional limb-darkening recovery, and stratified importance sampler are
implemented in the open-source package \texttt{pizzetti}, available at
\url{https://github.com/hippke/pizzetti}.

\begin{acknowledgements}
AI was used to derive the solution (Anthropic Claude Opus 5.5, Fable 5.1, and OpenAI Astra 6.0) and to draft
much of the text (Google Gemini Argon 4.0). R.~Heller acknowledges support from the German Aerospace
Agency (Deutsches Zentrum f{\"u}r Luft- und Raumfahrt) under PLATO Data Center grants 50OO1501 and
50OP1902. This paper includes data collected by the Kepler, K2, TESS, and CHEOPS missions. This work
made use of the software packages \texttt{pizzetti} \citep{pizzetti}, \texttt{emcee} \citep{ForemanMackey2013}, \texttt{batman}
\citep{Kreidberg2015}, \texttt{exoplanet} \citep{ForemanMackey2021}, \texttt{PyMC} \citep{AbrilPla2023}, \texttt{juliet} \citep{Espinoza2019}, \texttt{numba} \citep{Lam2015}, \texttt{NumPy} \citep{Harris2020}, \texttt{SciPy} \citep{Virtanen2020},
\texttt{lightkurve} \citep{Lightkurve2018}, \texttt{w\={o}tan} \citep{Hippke2019wotan}, \texttt{dynesty} \citep{Speagle2020}, and \texttt{corner} \citep{corner}.
\end{acknowledgements}

\bibliographystyle{aa}
\bibliography{references}

\begin{appendix}
\section{Equivalence of the cone prior to Kipping's prior}
\label{app:kipping}

Here we show that the flat prior on $\vc$ over the cone $\mathcal{C}$ (Sect.~\ref{sec:likelihood}) is equivalent to the standard prior of \citet{Kipping2013} up to the scalar weight of Eq.~(\ref{eq:weight}).
Kipping's prior is uniform in $(q_1,q_2)$ and hence over the allowed triangle in $(u_1,u_2)$.
It is therefore also uniform in the ratios $(c_0/c_2,c_1/c_2)$, which are a linear transformation of $(u_1,u_2)$ via Eq.~(\ref{eq:bern}).
Combining Kipping's prior with a conventional flat prior on the out-of-transit baseline flux $f_0$ yields a prior volume element proportional to $df_0\,d(c_0/c_2)\,d(c_1/c_2)$.

With $c_2$ and the two ratios as coordinates, the volume element of the cone is $d^3c = c_2^2\,dc_2\,d(c_0/c_2)\,d(c_1/c_2)$, which is likewise uniform in the ratios over the triangle $0\le c_0/c_2\le c_1/c_2\le1$.
At fixed ratios, the baseline flux $f_0 = \tfrac16 c_0 + \tfrac13 c_1 + \tfrac12 c_2$ is proportional to $c_2$, so $df_0 = (f_0/c_2)\,dc_2$ and hence $df_0\,d(c_0/c_2)\,d(c_1/c_2) = (f_0/c_2^3)\,d^3c$.
Relative to the flat prior on the cone, the conventional prior therefore differs only by the importance weight $w(\vc)=f_0/c_2^3$ of Eq.~(\ref{eq:weight}), which we apply to the joint posterior draws of $(\vth,\vc)$ (Sect.~\ref{sec:recover}).
We apply $w(\vc)$ after integrating over the cone rather than inside the integral, since multiplying the integrand by $f_0/c_2^3$ would spoil its Gaussian form.
Integrating under the flat cone prior $d^3c$ first preserves the Gaussian integral (Sect.~\ref{sec:likelihood}), and importance-reweighting the resulting joint draws $(\vth,\vc)$ by $w(\vc)$ recovers the target posterior exactly.
More generally, for any law with $K$ linear coefficients normalised by its central intensity $I(1)$, the same Jacobian gives $w=f_0/I(1)^{K}$, where $f_0$ is the unocculted disk integral ($I(1)=c_2$ for the quadratic law).
In practice, this reweighting incurs almost no loss of efficiency.
Even for a completely uninformative likelihood at fixed $f_0$, the weight, $w\propto(\tfrac16 c_0/c_2+\tfrac13 c_1/c_2+\tfrac12)^3$ at fixed $f_0$, has a Kish effective sample efficiency of $81\%$ across the triangle, and in our transit benchmarks the effective sample fraction is $\sim1$, since the data tightly pin $f_0$ and localise the ratios.

\section{Benchmark setup and target-level results}
\label{app:tests}

\begin{figure*}
\centering
\includegraphics[width=\textwidth]{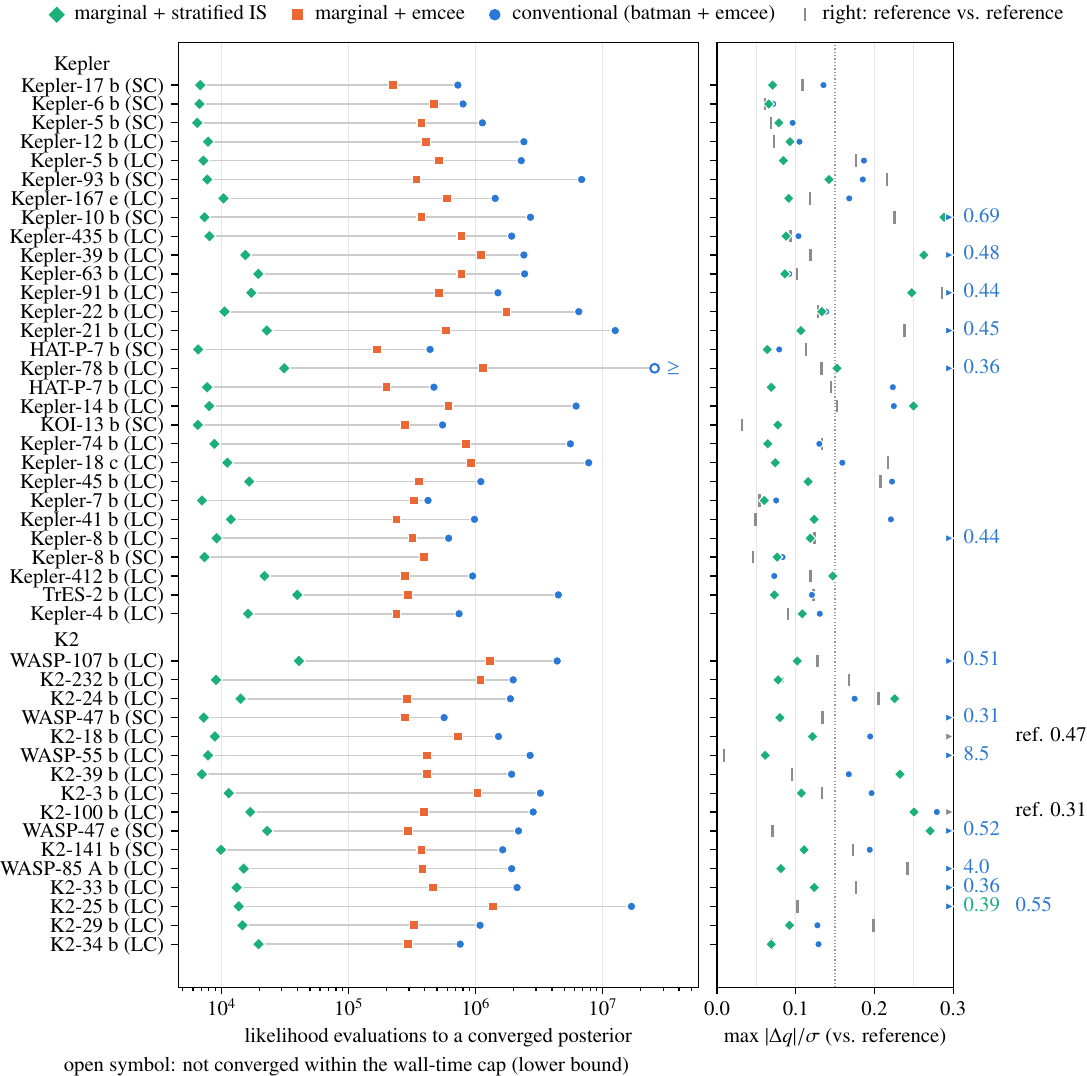}
\caption{Target-level benchmark results for Kepler and K2 (grouped by mission and sorted by impact
parameter). Left: likelihood evaluations required to reach a converged posterior for stratified importance
sampling (green diamonds), \texttt{emcee} on the marginal posterior (orange squares), and the
conventional fit with \texttt{emcee} (blue circles). Right: maximum quantile difference $|\Delta q|/\sigma$
between stratified importance sampling and the reference MCMC run (diamonds), between the conventional fit and the reference (circles, worse of two seeds), and
between two independent reference MCMC runs (grey bars). The vertical dotted line marks $0.15\sigma$, and
values exceeding the axis range are marked by triangles at its edge and printed to the right of the panel.}
\label{fig:tests}
\end{figure*}

\begin{figure*}
\centering
\includegraphics[width=\textwidth]{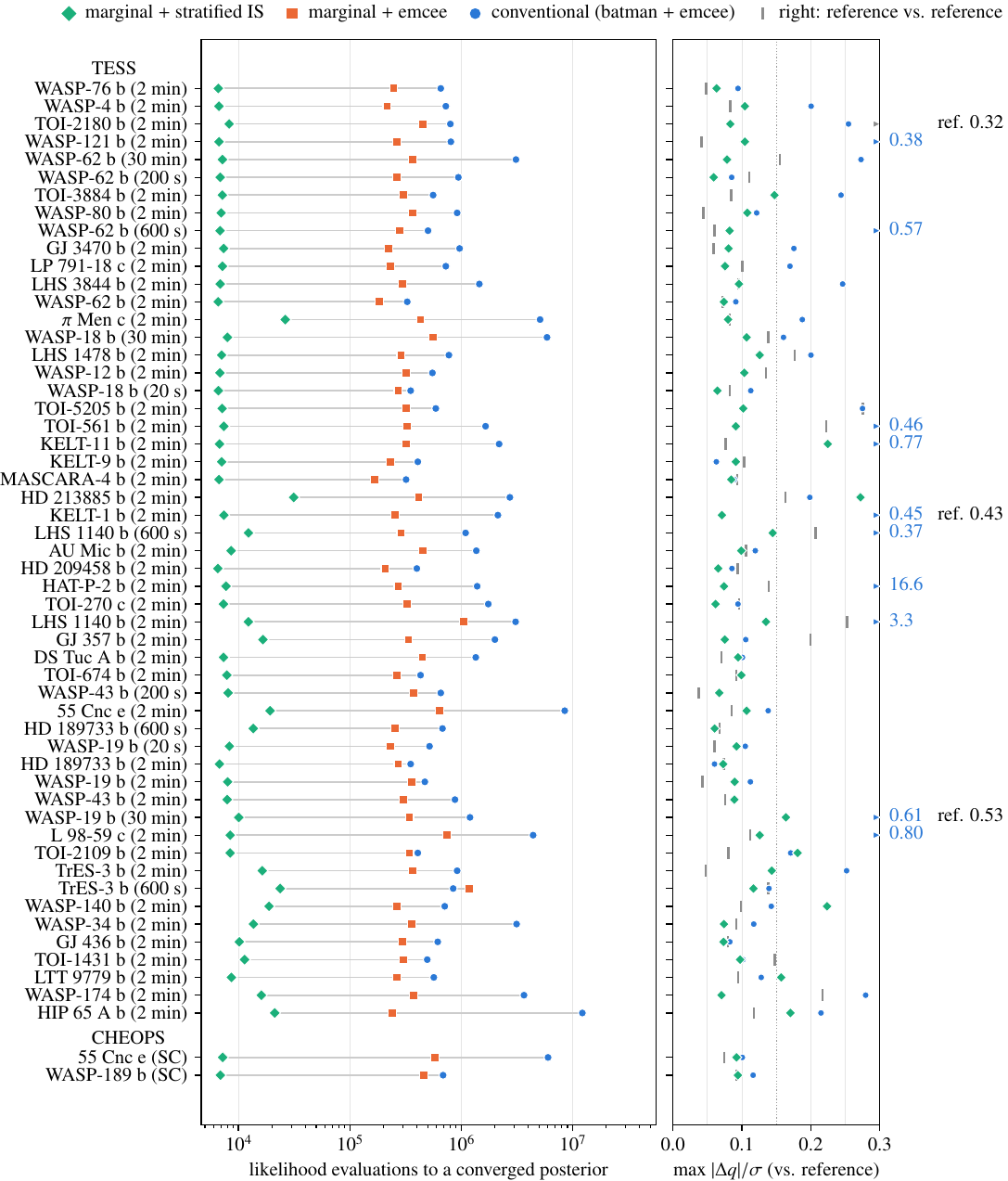}
\caption{As Fig.~\ref{fig:tests}, for TESS and CHEOPS.}
\label{fig:tests2}
\end{figure*}

Figures~\ref{fig:tests} and~\ref{fig:tests2} show the likelihood evaluation counts and quantile accuracy
for each of the 100 Kepler, K2, TESS, and CHEOPS light curves summarised in Sect.~\ref{sec:kepler} and
Table~\ref{tab:tests}. All three strategies of Sect.~\ref{sec:tests} sample the same posterior under uniform priors in $\vth$, $(q_1,q_2)$, and $f_0$. Before phase-folding, transits of
additional planets were masked and per-sector or per-transit mid-times were
aligned where ephemeris drift would smear ingress and egress. Where catalogue
parameters lay far from the data, all samplers were initialised from a preliminary least-squares fit. Four targets were excluded because \texttt{emcee} itself failed to converge reproducibly within $10^8$
evaluations, leaving no reference posterior. Stratified importance sampling passed its diagnostics on all four in all three runs
($\hat k<0.5$, except one run on HAT-P-11\,b at $\hat k=0.66$), although without a reference this does not establish its accuracy there.

For long-cadence exposures, we integrated the transit model over sub-exposures placed at the midpoints of equal sub-intervals.
This differs from the edge-inclusive grid of \texttt{batman} (version 2.5.1), which places the outermost of its $k$ points on the exposure edges, so that its rms width exceeds that of the midpoint grid by a factor of $k/(k-1)$, or $15/14$ for $k=15$.
For a hot Jupiter ($p=0.12$, $a/\Rs=8.8$, $b=0.5$, period 3.5\,d) in a 1765.5\,s exposure with $k=15$, the peak model error against a 4001-point midpoint reference is 147\,ppm with \texttt{batman} and 3.8\,ppm with midpoints.
These errors decrease approximately as $1/k$ and $1/k^2$, respectively, so this discrepancy reflects the choice of quadrature rather than an error in the transit model itself.
Refitting 41 of the 43 light curves with exposures longer than 120\,s on the edge-inclusive grid moved the posterior median of $b$ by more than $1\sigma$ on 11 targets and by up to $3.2\sigma$ (HAT-P-7\,b, $k=15$), nearly always towards smaller $b$ and larger $a/\Rs$, as the fit compensates for the additional smearing.

The reference posterior for each target was obtained by running \texttt{emcee} on the marginal posterior
to $50\tau$. In both \texttt{emcee} strategies, any
walker whose mean log-posterior over 500 steps stays more than 25 nats below the median walker in
two consecutive checks is reset next to an active walker, and the convergence diagnostics restart. Each
strategy was run with independent seeds (three runs for stratified importance sampling, two for each
\texttt{emcee} strategy), and we report the median evaluation count.

On 14 light curves the unstratified sampler and the $50\tau$ reference differed by more than twice the
inter-chain noise floor of the reference. Longer chains showed that this arises
from heavy low-$b$ or grazing tails whose autocorrelation times are underestimated at $50\tau$. On 11 of them the discrepancy stays below $0.25\sigma$. The others are Kepler-39\,b ($0.26\sigma$), WASP-47\,e ($0.27\sigma$), and K2-25\,b ($0.39\sigma$, Sect.~\ref{sec:kepler}). For five light curves (WASP-55\,b, K2-33\,b, K2-25\,b, Kepler-39\,b, LHS~1140\,b) we replaced the standard reference chains by longer ones, in part initialised from the importance draws. In the
most extreme case (LHS~1140\,b), standard \texttt{emcee} chains never entered a grazing tail ($b+p>1$) holding 2--8\% of the posterior mass, which importance sampling found automatically. Long chains initialised from the importance draws confirmed this tail weight. The \texttt{emcee} costs in Table~\ref{tab:tests} and Figs.~\ref{fig:runtime} to~\ref{fig:tests2} always count the two standard runs of 32 walkers started from the catalogue values and stopped at $50\tau$, not these reference chains.

\section{Algorithmic details of profile importance sampling}
\label{app:sampler}

Here we document the proposal parameters, diagnostic checks, and multi-stage refinement procedure of the
profile importance sampler introduced in Sect.~\ref{sec:profile}. At each node of the adaptive grid in $b$ (constructed from the global mode out to $\Delta\ell(b)=-12$ nats or the boundary $b=0$), the conditional maximum over $\vth'$ is found by a coarse Powell search followed by BFGS with finite-difference steps of $10^{-3}$ conditional standard deviations, stopping at a gradient of the same size (smaller steps fall below the numerical noise of the log-posterior). Once the grid has been
constructed, we draw $b$
from the piecewise-linear density $\propto e^{\ell(b)}$ on the grid and draw the remaining geometric
parameters $\vth'$ conditionally from a multivariate Student-$t$ distribution with five degrees of
freedom, whose mean $\boldsymbol{\mu}(b)$ and covariance $\mathsf{S}(b)$ are linearly interpolated in $b$ and
inflated in scale by a factor of 1.2. To guard against any probability mass lying just beyond the profiled
support, a further 10\% of the draws are taken from a broad Student-$t$ distribution with twice the
standard deviation of the weighted profile draws, and all draws are weighted against the mixture of both components. If the profile stops short of part of the posterior, draws from the broad component receive
large weights there, alerting the Pareto tail diagnostic $\hat k$ \citep{Vehtari2024}. Each stage draws $n=2048$ points in eight replicates
with independent scrambles. Once a result passes the diagnostics below, up to $4n$ further draws from its final proposal are added until
the spread of the replicate quantiles (2.5 to 97.5\%) implies a Monte Carlo error below $0.03\sigma$ and the effective sample size after
the limb-darkening draws is at least 4000. The effective sample size alone would not show the gain of quasi-random points, whose weights
look like those of independent draws.

We accept the initial profile draws only when $\hat k<0.5$ (where the importance weights have finite
variance), rather than at the customary threshold of $0.7$, because along narrow curved ridges the
Laplace volume at the grid nodes can underestimate the local posterior mass even when $\hat k$ lies
between $0.5$ and $0.7$. Enforcing the stricter threshold $\hat k<0.5$ triggers up to four progressive refinement stages. If $\hat k\ge0.5$, a second stage draws from a defensive mixture
\citep{Hesterberg1995} of the profile proposal and a Student-$t$ distribution fitted to the weighted
first-stage samples, combining all draws via the balance heuristic \citep{Veach1995}. If the combined
draws still yield $\hat k\ge0.7$, the grid in $b$ is refined by inserting midpoints wherever the linear
interpolation of $\boldsymbol{\mu}(b)$ deviates from the true conditional mode by more than $0.25$
conditional standard deviations (up to ten additional nodes), and the sampling and defensive-mixture
stages are repeated on the refined grid. If the diagnostics still fail ($\hat k\ge0.5$, an
effective sample size below 25\% of the total draws, or a profile that did not close within its grid),
the posterior is split at the grazing boundary as described below. Finally, if this does not pass either,
all weighted draws from previous stages are pooled and refined using adaptive multiple importance
sampling \citep{Cornuet2012} in unbounded coordinates. Each iteration draws from a Student-$t$ mixture
fitted to all weighted draws accumulated so far, augmented by a broad component spanning the full prior
box, and weights all draws against the combined mixture of all proposals until $\hat k<0.7$, the
effective sample size exceeds 25\%, and the posterior quantiles change by less than $0.1\sigma$ between
iterations.

The stratified stage of Sect.~\ref{sec:strata} replaces the pair $(p,b)$ on each side of $\gamma=1$, where $b$ is taken at conjunction for a fixed eccentric orbit. On the
non-grazing side, we use $(p,\beta)$ with $\beta=b/(1-p)$, so that the oblique boundary becomes the fixed wall $\beta=1$. On the
grazing side, we use $(\ln\lambda,v)$. Here $\lambda=p^2(1+\gamma)$ is about twice the transit depth, which the data fix along
the ridge, and $v=(\ln p-\ln p_0)/(\ln p_{\rm max}-\ln p_0)$ with $p_0=\max(\sqrt{\lambda/2},p_{\rm min})$ is the position along the ridge. The walls $v=0$
(the boundary $\gamma=1$, or the lower bound on $p$) and $v=1$ (the upper bound on $p$) are fixed. Each density includes its Jacobian, $1-p$ and $\lambda\ln(p_{\rm max}/p_0)$
respectively, so that the integrals are unchanged. Profiling along $\beta$ or $v$, with half the draws of the single profile on each side,
gives the integrals $I_{\rm n}$ and $I_{\rm g}$, whose ratios to their sum weight the draws of the two sides. A side holding at least $10^{-3}$ of the posterior that fails
$\hat k<0.5$ or an effective sample size of 25\% is refined by adaptive multiple importance sampling in its own coordinates, without leaving that side.
The split is rejected if a side has no proposal, if the stratum containing the global mode peaks more than 2 nats below that mode, or if the share of a side falls far below the estimate from the first profile.

Two further steps complete the recipe. A first profile that closes short of the boundary points to a cut-off by the cone, so before any split the sampler tries a proposal built without the orthant
probability, weighted against the full posterior. If the split is rejected or not available (for example with a Gaussian process, or where the bounds exclude grazing orbits), the profile is repeated in bounded coordinates, with $b/(1+p)$ for grazing posteriors, before
the final adaptive stage. As a test on purely grazing transits, we injected 120 signals with $1-p<b<1+p/2$ into white noise and fitted them with an upper bound on $p$ of 0.15 or 0.5, in 60 runs each. All runs passed
the diagnostics, at median costs of $39\,000$ and $42\,500$ evaluations against $52\,000$ and $57\,000$ without the split. The integrals of the two versions agree to within $0.054$ nats. In 32 of the 120 runs the split was rejected and the bounded profile took over.

\section{Evaluating the orthant probability}
\label{app:orthant}

Here we summarise the two complementary quadrature formulations used to evaluate the orthant probability
$P(\vth)$ in Eq.~(\ref{eq:marg}) for the quadratic law. We write $\bar{\boldsymbol{\delta}}=\mD\hat{\vc}$ and
$\mathsf{V}=\mD\mF^{-1}\mD^{\mathsf T}$.

\emph{Orthant transform.} We order the three constraints by increasing $\bar\delta_k/\sqrt{V_{kk}}$ and let
$\mathsf{L}$ denote the lower-triangular Cholesky factor of $\mathsf{V}$. Writing
$\boldsymbol{\delta}=\bar{\boldsymbol{\delta}}+\mathsf{L}\boldsymbol{z}$ with $\boldsymbol{z}\sim\mathcal{N}(0,\mathsf{I})$,
integrating over $z_1$, $z_2$, and $z_3$ in turn, and changing variables via the univariate standard normal
cumulative distribution function $\Psi$ yields \citep{Genz1992}
\begin{equation}
P = e_1\int_0^1 e_2(x_1)\int_0^1 e_3(x_1,x_2)\,dx_2\,dx_1 ,
\label{eq:genz}
\end{equation}
\begin{align}
e_1 &= \Psi\!\left(\frac{\bar\delta_1}{L_{11}}\right), \quad
e_2 = \Psi\!\left(\frac{\bar\delta_2+L_{21}z_1}{L_{22}}\right), \nonumber\\
e_3 &= \Psi\!\left(\frac{\bar\delta_3+L_{31}z_1+L_{32}z_2}{L_{33}}\right), \nonumber
\end{align}
where $z_k=-\Psi^{-1}[(1-x_k)\,e_k]$. If the off-diagonal elements of $\mathsf{L}$ vanish, $e_2$ and $e_3$
are constants and $P$ reduces to a product of three error functions. Otherwise, each integral over
$x_k\in[0,1]$ is evaluated with a fixed 12-point Gauss--Legendre rule after applying the endpoint-smoothing
polynomial map $x=\xi^2(3-2\xi)$. For the linear and power-2 laws ($K=2$), only the outer integral over $x_1$
remains. Constraints satisfied by more than $6\sigma$ ($\bar\delta_k/\sqrt{V_{kk}}>6$) are omitted whenever $P$ is
not in the extreme tail, whereas in the deep tail ($P\ll 1$) where direct quadrature would underflow, we
evaluate $\ln P$ via the asymptotic expansion obtained by conditioning successively on the most strongly
violated constraint.

\emph{Ray integral.} In the baseline-separated coordinates $\vc'=(f_0,c_1,c_2)$, where
the unconstrained Gaussian posterior has mean $\hat{\vc}'$ and precision matrix
$\mathsf{G}$, every point inside the physical cone can be parametrised along rays from the origin as
$\vc'=f_0\,\boldsymbol{r}$ with $\boldsymbol{r}=(1,v_1,v_2)$, where $(v_1,v_2)$ lies in
the triangle $\mathcal{T}$ with vertices $(0,2)$, $(1,1)$, and $(\tfrac65,\tfrac65)$
(the intersections of the three extreme rays $c_0=c_1=0$, $c_0=c_1=c_2$, and $c_0=0,c_1=c_2$ of the cone
with the plane $f_0=(c_0+2c_1+3c_2)/6=1$), and
$d^3c'=f_0^2\,df_0\,d^2v$. Along each ray, the Gaussian exponent is quadratic in $f_0$. Defining
$\nu=\boldsymbol{r}^{\mathsf T}\mathsf{G}\boldsymbol{r}$,
$\tilde f=\boldsymbol{r}^{\mathsf T}\mathsf{G}\hat{\vc}'/\nu$,
$\zeta=\sqrt\nu\,\tilde f$, and
$Q=\hat{\vc}'^{\mathsf T}\mathsf{G}\hat{\vc}'-\nu\tilde f^2$,
the radial integral over $f_0>0$ evaluates in closed form as the second moment of a truncated univariate
Gaussian, leaving the two-dimensional integral
\begin{equation}
P = \frac{|\mathsf{G}|^{1/2}}{(2\pi)^{3/2}}\int_{\mathcal{T}} \frac{e^{-Q/2}}{\nu^{3/2}}
\left[\sqrt{2\pi}\,(1+\zeta^2)\,\Psi(\zeta)+\zeta\, e^{-\zeta^2/2}\right] d^2v .
\label{eq:ray}
\end{equation}
To integrate over $\mathcal{T}$, we first whiten $(v_1,v_2)$ using the local Gaussian approximation to $e^{-Q/2}$ around $(\hat c_1,\hat c_2)/\hat f_0$, rotate to its principal axes, and split the triangle at its middle vertex along the axis of larger extent.
We then centre the outer quadrature rule on the point of $\mathcal{T}$ nearest to that mean, where the probability mass concentrates whenever the mean lies outside the triangle.
Finally, we apply nested Gauss--Legendre quadrature with 12 points along the outer axis and 8 along each inner slice (increasing to 12 where a slice lies more than 3 standard deviations from the mean), substituting the exact error-function integral $\Psi$ along slices that span more than 2.5 standard deviations.
The error comes from the outer rule. On posterior draws of the 82 benchmark light curves that need the ray integral, $\ln P$ differs from a 48-point rule by a median of $7\times10^{-6}$ nats with either 8 or 12 points per slice.

\emph{Blending.} Equation~(\ref{eq:ray}) remains accurate wherever the Gaussian lies relative to the cone, including
far outside it, where the fixed 12-point rule of Eq.~(\ref{eq:genz}) can be wrong by many nats. Conversely, when all
three constraints hold by many standard deviations, $P\to1$ and Eq.~(\ref{eq:genz}) is exact and much cheaper. Let
$h=\min_k\bar\delta_k/\sqrt{V_{kk}}$ denote the smallest constraint margin. We combine the two estimators smoothly via
\begin{align}
\ln P &= (1-W)\ln P_{\rm ray} + W\ln P_{\rm orthant}, \label{eq:blend}\\
W &= \epsilon^2(3-2\epsilon), \quad \epsilon=\min\!\left[\max\!\left(\frac{h-4.5}{1.5},0\right),1\right], \nonumber
\end{align}
so that the ray integral alone is used for $h\le 4.5$, the orthant transform alone for $h\ge 6$, and $\ln P$
remains continuously differentiable in $\vth$ across the transition. Both estimators approximate the
same integral $P(\vth)$, so blending them leaves the target posterior unchanged within the numerical precision
established in Sect.~\ref{sec:likelihood}.

\section{Runtime with a joint Gaussian process}
\label{app:gp_runtime}

To measure the cost of the joint GP model of Sect.~\ref{sec:gp}, we fitted the 100 light curves of the benchmark again on their undetrended photometry.
The data are the cadences and transits of the benchmark (Sect.~\ref{sec:kepler}) without the biweight filter, in windows of $\pm2.5\,T_{14}$ around the individual transits.
The three GP hyperparameters are sampled together with the transit geometry, as in Sect.~\ref{sec:gp}.
Runtimes are the wall-clock times of the fits on one core of an AMD Ryzen~9 7950X from the median of three seeds per light curve.
The runtimes of the detrended fits are taken from Fig.~\ref{fig:runtime}, computed as the product of the evaluation count and the per-evaluation cost (Sect.~\ref{sec:runtime}).

\begin{figure}
\centering
\includegraphics{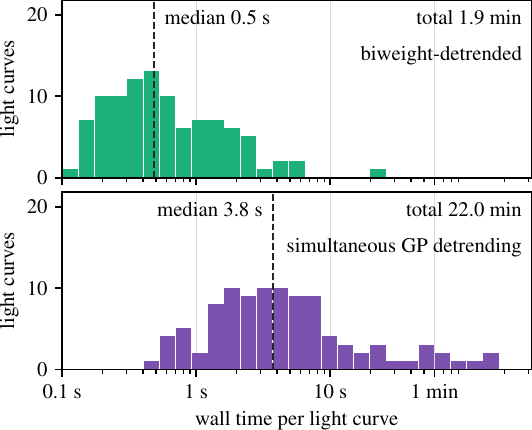}
\caption{Single-core runtime per light curve for the 100 benchmark light curves.
Top: stratified importance sampling on the biweight-detrended light curves (the green histogram of Fig.~\ref{fig:runtime}b).
Bottom: the same sampler on the undetrended light curves with a GP fitted jointly with the transit (Sect.~\ref{sec:gp}), wall-clock time, median of three seeds.
Dashed lines mark the medians.}
\label{fig:gp_runtime}
\end{figure}

The GP fits need a median of 3.8\,s per light curve and 22\,min in total, against 0.5\,s and 1.9\,min for the detrended fits (Fig.~\ref{fig:gp_runtime}).
Per light curve the ratio has a median of 7 (10--90\% range 2.5--20).
The GP fits need a median of 1.5 times as many likelihood evaluations, for their three additional sampled parameters, and each evaluation takes a median of 3.7 times as long.

\end{appendix}

\end{document}